\documentclass{article}

\usepackage[margin=0.9in]{geometry}
\usepackage{lmodern}

\usepackage[round]{natbib}

\usepackage{graphicx}
\usepackage[colorlinks=true]{hyperref}

\usepackage{url}

\usepackage{tepper}
\usepackage{amssymb}

\usepackage{booktabs}

\title{Fix the Code, Tune the Gain: A Gain--Shape Family for Embedding Quantization}
\author{Mariano Tepper \qquad Tommaso Teofili \qquad Thomas Veasey\\[2pt]
Elastic\\
\texttt{\char`\{mariano.tepper,tommaso.teofili,tveasey\char`\}@elastic.co}}
\date{}

\begin{document}

\maketitle

\begin{abstract}
Gain--shape quantizers compress an embedding into a discrete code for its direction and a scalar gain for its magnitude. Existing methods fix the gain in advance, with arguments about the reconstruction: the projection gain minimizes the mean-squared reconstruction error, the stored norm preserves the vector's length, and the unbiased gain of DRIVE and RaBitQ removes the bias of inner-product estimates. None of these criteria targets recall, the quantity that matters in retrieval. We show that these gains are members of a single one-parameter family, obtained by minimizing an anisotropic loss whose weight $\lambda\in[0,1]$ trades the error parallel to the vector against the orthogonal error. For every $\lambda$, the best code is the same: the cosine-optimal code that RaBitQ already uses. RaBitQ's quantizer is therefore the $\lambda \to 0$ end of the family, the projection gain is the $\lambda = 1$ end, and the stored norm lies between them. Because the code does not depend on $\lambda$, it can be computed once and the gain moved along the family afterwards. The same family describes Lucene's Optimized Scalar Quantizer (OSQ), which minimizes the same loss but ties its rounding thresholds to its scale, so that changing $\lambda$ moves its code as well as its gain. On 16 embedding datasets of the VIBE benchmark, with up to 21 million vectors, fixing the code and tuning the gain matches OSQ at one bit and is ahead of it at two bits on all 16 datasets, by $1.6$ points of recall@10 on average (significantly on 14). Most datasets prefer gains near the unbiased gain, which RaBitQ uses, but at one bit several prefer a gain between the unbiased and the stored-norm gains, which beats RaBitQ's gain by up to $1.9$ points and every gain used in the literature by up to $1.5$.

\end{abstract}

\section{Introduction}\label{sec:setting}

Vector search over learned embeddings underlies retrieval and retrieval-augmented generation, and at scale the embeddings must be compressed to meet system requirements, e.g., to fit in memory and be scanned quickly \citep{Jegou2011pq,Aguerrebere2023lvq,Jaasaari2025vibe}. Quantization replaces each vector with a short code from which inner products with a query are estimated directly; for retrieval, what matters is how well these estimates preserve the ranking of each query's nearest neighbors.

Gain--shape quantizers store, for each vector, a discrete code for its direction and a scalar gain for its magnitude \citep{Sabin1984product,Gersho1992vq,Hamkins2002spherical}, a structure shared by recent quantizers for high-dimensional vectors and embeddings \citep{Vargaftik2021drive,Vargaftik2022eden,Gao2024rabitq,Gao2025extrabitq,Tepper2026ash,Tepper2026dr}. The gain is usually fixed by an argument about the reconstruction: the projection gain minimizes the mean-squared reconstruction error \citep{Sabin1984product,Gersho1992vq,Vargaftik2021drive}, the stored norm preserves the length \citep{Hamkins2002spherical,Tepper2026dr}, and the unbiased gain removes the bias of inner-product estimates \citep{Vargaftik2021drive,Vargaftik2022eden,Gao2024rabitq,Gao2025extrabitq} (these gains are defined in \zcref{sec:fixedCodeScale}). None of these criteria targets the ranking that retrieval depends on. The gain scales the estimated score of each candidate: a larger gain removes the bias contributed by the component of the query along the vector, but amplifies the noise contributed by the orthogonal component \citep{Tepper2026dr}. Which effect matters more depends on the data, so the best gain is an empirical question rather than a property of the quantizer. Indeed, \citet{Tepper2026dr} found that switching between the stored-norm and unbiased gains changes recall@10 by up to $12$ points in either direction across sixteen embedding datasets.

Choosing the gain is not always free. Scalar quantizers that store a per-vector interval, such as LVQ \citep{Aguerrebere2023lvq} and Lucene's Optimized Scalar Quantizer \citep[OSQ;][]{Veasey2024osq}, use the same interval to set both the rounding thresholds and the reconstruction scale, so changing the scale changes the code. OSQ makes this coupling explicit: it fits the interval by minimizing the anisotropic loss of ScaNN \citep{Guo2020scann}, whose weight $\lambda$ trades the error parallel to the vector against the orthogonal error, and Lucene ships $\lambda=0.1$. This raises three questions. What does $\lambda$ select? What does tying the code to the scale cost? And is there a principled way to choose the gain?

\begin{figure}[t]
\centering
\includegraphics[width=0.62\textwidth]{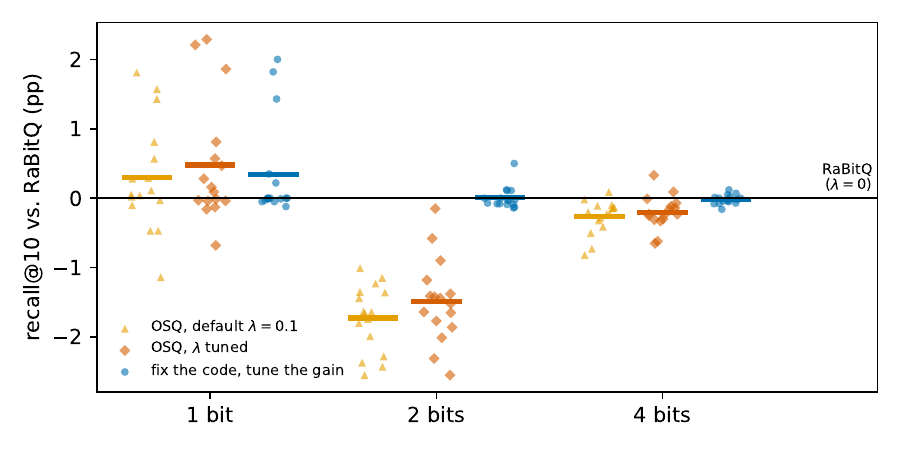}
\caption{Moving the gain away from RaBitQ's unbiased end helps at one bit, by up to $2$ points on some datasets, and costs at most $0.16$ points anywhere; OSQ, whose code moves with $\lambda$, falls $1.5$ points behind RaBitQ at two bits even with $\lambda$ tuned per dataset. Recall@10 minus that of RaBitQ, the cosine-optimal code with the unbiased gain ($\lambda=0$; horizontal line), in percentage points, on the 16 VIBE embedding datasets (dots; bars: means), at rotation seed $0$. OSQ, default: Lucene's $\lambda=0.1$. For OSQ with $\lambda$ tuned, and for the cosine-optimal code with the gain $\gamma_\lambda$ (fix the code, tune the gain), $\lambda\in\{0,0.1,\dots,1\}$ is chosen per dataset by 2-fold cross-fitting over queries.}
\label{fig:teaser}
\end{figure}

\begin{table}[t]
\centering
\caption{Existing gain--shape quantizers are points of the family, at fixed values of $\lambda$; only OSQ couples its code to $\lambda$. The other methods fix their code independently of the gain. OSQ is a member of the family at one bit, except that its rounding threshold sits slightly off zero (\zcref{sec:expOneBit}), and at $\lambda=1$ its optimum over symmetric intervals is the cosine-optimal quantizer; elsewhere its problem is a constrained version of the family's. $^\dagger$ASH and \citet{Tepper2026dr} project the vector to fewer dimensions before quantizing it and store gains relative to its norm before the projection. Their gains equal the stored-norm and unbiased members of the family when no dimension is removed, and are otherwise larger by $1/\rho$, where $\rho$ is the fraction of the norm the projection retains.}
\label{tab:family}
\small
\setlength{\tabcolsep}{3pt}
\begin{tabular}{llll}
\toprule
method & code & gain & $\lambda$ \\
\midrule
Least-squares gain--shape \citep{Sabin1984product} & any & projection, $\cos\theta$ & $1$ \\
XNOR-Net \citep{Rastegari2016xnor} & sign & projection, $\cos\theta$ & $1$ \\
Spherical codes \citep{Hamkins2002spherical} & spherical code & stored norm, $1$ & $\tfrac{\cos\theta}{1+\cos\theta}$ \\
DRIVE \citep{Vargaftik2021drive} & sign, rotated & projection or unbiased & $1$ or $0$ \\
EDEN \citep{Vargaftik2022eden} & Lloyd--Max, rotated & unbiased, $1/\cos\theta$ & $0$ \\
RaBitQ \citep{Gao2024rabitq} & sign, rotated & unbiased, $1/\cos\theta$ & $0$ \\
Extended RaBitQ \citep{Gao2025extrabitq} & cosine-opt. & unbiased, $1/\cos\theta$ & $0$ \\
ASH \citep{Tepper2026ash} & cosine-opt. & stored norm$^\dagger$ & $\approx\tfrac{\cos\theta}{1+\cos\theta}$ \\
\citet{Tepper2026dr} & cosine-opt. & stored norm$^\dagger$ / unbiased$^\dagger$ & $\approx\tfrac{\cos\theta}{1+\cos\theta}$ / $\approx0$ \\
OSQ, $b=1$ \citep{Veasey2024osq} & $\approx$ sign & $\gamma_\lambda$ & any \\
OSQ, $\lambda=1$ & $\approx$ cosine-opt. & projection, $\cos\theta$ & $1$ \\
OSQ, $b>1$, $\lambda<1$ & depends on $\lambda$ & coupled to the code & -- \\
\bottomrule
\end{tabular}
\end{table}

We answer them by decoupling the two. Relaxing OSQ's problem so that code and scale are optimized separately yields a family of gains $\gamma_\lambda$, indexed by the same $\lambda$, that contains the projection gain ($\lambda=1$), the stored norm, and the unbiased gain ($\lambda\to0$). For every $\lambda$, the optimal code is the same: the cosine-optimal code. The family organizes existing quantizers along one axis (\zcref{tab:family}). At $\lambda = 1$ it gives the projection gain of classical gain--shape coding and of XNOR-Net. At $\lambda = \cos\theta/(1+\cos\theta)$ it gives the stored norm. As $\lambda \to 0$ it gives the unbiased gain, which, together with the cosine-optimal code, is the quantizer of RaBitQ \citep{Gao2024rabitq,Gao2025extrabitq}. In this view RaBitQ is not one design choice among many but the $\lambda=0$ end of a continuum. The question becomes whether, and when, a dataset wants to move away from it. Since the code is shared, moving along the family requires no re-encoding: only the gain stored with each vector changes, recomputed from the vector's cosine and norm. \zcref{fig:teaser} measures every quantizer we study against this $\lambda = 0$ reference.

Our contributions are:
\begin{itemize}
\item A one-parameter family of gains for gain--shape quantizers, derived from an anisotropic loss, that contains the projection, stored-norm, and unbiased gains (\zcref{lem:fixedCodeScale}), together with the result that the cosine-optimal code is optimal for every member of the family (\zcref{prop:decoupled,cor:lambdaZero}).
\item An analysis of OSQ as a constrained member of the family: its weight $\lambda$ selects a gain; the constraint does not bind at $\lambda=1$ or at one bit (\zcref{lem:symOsqOne,cor:oneBitScale}); below $\lambda=1$, it costs OSQ code quality, which we measure directly in the cosine between a vector and its code.
\item A study on 16 embedding datasets of the VIBE benchmark \citep{Jaasaari2025vibe}, with full corpora of up to 21 million vectors and three random rotations. Fixing the code and tuning the gain matches OSQ at one bit and improves recall@10 at two bits on every dataset, by $1.6$ points on average, while storing one float fewer per vector. Against the fixed unbiased gain of RaBitQ, the $\lambda=0$ member of the family, it gains up to $1.9$ points at one bit. The best gain depends on the dataset and, at one bit, lies between the unbiased and the stored-norm gains on several datasets.
\end{itemize}

\zcref[S]{sec:related} reviews related work, \zcref{sec:background} describes OSQ and how scores are estimated from residual codes, \zcref{sec:general} derives the gain family and its optimal code, \zcref{sec:experiments} presents the experiments, and \zcref{sec:conclusion} concludes.

\section{Related work}\label{sec:related}

Compressing vectors for similarity search goes back to locality-sensitive hashing \citep{Indyk1998lsh}, in particular to the random-hyperplane hashing of \citet{Charikar2002simhash}, which keeps the signs of a randomly projected vector: a one-bit code after a random rotation. Learned binary codes followed \citep{Weiss2008spectral,Gong2013itq}, as did product quantization \citep{Jegou2011pq} and its rotated variants \citep{Ge2013opq}, which learn codebooks over subspaces of the vectors. ScaNN \citep{Guo2020scann} replaced the reconstruction loss of these codebooks with an anisotropic, score-aware loss that weighs the error parallel to a vector more heavily than the orthogonal error. Scalar quantizers with a per-vector interval trade some accuracy for much simpler distance computations: LVQ \citep{Aguerrebere2023lvq}, which LeanVec \citep{Tepper2024leanvec} combines with dimensionality reduction, and OSQ \citep{Veasey2024sq,Veasey2024osq}, which fits its interval by minimizing ScaNN's loss. This note concerns the scale that such quantizers store with each code.

Gain--shape quantization separates a vector's direction from its magnitude \citep{Sabin1984product,Gersho1992vq}. For a fixed shape codeword, the gain that minimizes the mean-squared reconstruction error is the projection of the vector onto it, whereas spherical codes quantize the norm itself \citep{Hamkins2002spherical}. The same least-squares scale appears in binary networks, where XNOR-Net approximates a weight tensor by a scaled sign pattern \citep{Rastegari2016xnor}.

A random rotation makes the coordinates of a vector nearly identically distributed, so a simple scalar code after the rotation loses little. DRIVE \citep{Vargaftik2021drive} and EDEN \citep{Vargaftik2022eden} transmit the quantized coordinates of a rotated vector with a scale chosen either to minimize the reconstruction error or to make the estimate unbiased. RaBitQ \citep{Gao2024rabitq} uses the sign code with an unbiased estimator for nearest-neighbor search, and its extension to more bits \citep{Gao2025extrabitq} replaces the sign code with the cosine-optimal code on a uniform grid; ASH \citep{Tepper2026ash} combines such codes with learned dimensionality reduction. TurboQuant \citep{Zandieh2026turboquant} instead quantizes each rotated coordinate with a fixed codebook matched to its distribution, and removes the bias of inner products with a one-bit correction of the residual rather than with a per-vector gain. \citet{Tepper2026dr} derive the distortion and score error of such rotate-then-quantize schemes and compare the stored-norm and unbiased gains. Each of these methods fixes the gain by a single criterion; none treats it as a parameter to choose for the task at hand.

\section{Background: OSQ and score estimation}\label{sec:background}

Next, we describe OSQ and how inner products are estimated from residual codes; our core contributions in \zcref{sec:general} are based on both.

To quantize a vector $\vect y\in\Real^d$ at $b$ bits per dimension, OSQ rounds every coordinate $y_j$ to one of $n+1$ evenly spaced levels ($n \defeq 2^b-1$) spanning a per-vector interval $[\underline a,\overline a]$. With step $\Delta \defeq (\overline a - \underline a)/n$, the integer code and the reconstruction of a coordinate $y$ are
\begin{equation}
    \operatorname{code} (\underline a,\overline a \,; y)
    \defeq
    \argmin_{\ell\in\{0,\dots,n\}} \bigl|y - (\underline a + \ell\Delta)\bigr| ,
    \qquad
    \operatorname{quant} (\underline a,\overline a \,; y)
    \defeq
    \underline a + \Delta \operatorname{code} (\underline a,\overline a \,; y) .
    \label{eq:osqQuant}
\end{equation}
We denote by $\operatorname{code} (\underline a,\overline a \,; \vect y)$ and $\operatorname{quant} (\underline a,\overline a \,; \vect y)$ their element-wise application. 
For a given $\lambda\in[0,1]$, OSQ chooses the interval by approximately solving, with a few coordinate-descent steps from a fixed initialization (\zcref{sec:symOsqOne}), the problem
\begin{equation}
    \min_{\underline a,\overline a} \mathcal L (\vect y - \operatorname{quant} (\underline a,\overline a \,; \vect y)) ,
\end{equation}
where the reconstruction error is defined by
\begin{equation}
    \mathcal L (\vect \epsilon)
    \defeq
    (1-\lambda)\,\frac{ \langle \vect y , \vect \epsilon \rangle^2}{\norm{\vect y}{2}^2}
    +
    \lambda \norm{ \vect \epsilon }{2}^2 .
    \label{eq:osqLoss}
\end{equation}
At $\lambda=1$ this is plain mean-squared reconstruction error; as $\lambda\to0$ it increasingly penalizes only the error component parallel to $\vect y$, the part that biases inner products with centered queries aligned with $\vect y$ (see \zcref{eq:scoreDecomp} below). Since $\norm{\vect\epsilon}{2}^2$ splits into the squared norms of its components parallel and orthogonal to $\vect y$, \zcref{eq:osqLoss} equals $\norm{\vect\epsilon_\parallel}{2}^2+\lambda\norm{\vect\epsilon_\perp}{2}^2$: the anisotropic loss of ScaNN \citep{Guo2020scann}, whose ratio of parallel to orthogonal weight is $\eta=1/\lambda$. Lucene ships $\lambda=0.1$.

OSQ encodes each database vector $\vect v$ through its residual $\vect x \defeq \vect v - \vect\mu$ against a centroid $\vect \mu$. 
Then, the inner product between a query $\vect q$ and a database vector decomposes exactly as
\begin{equation}
    \langle\vect q,\vect v\rangle
    =
    \langle\vect q,\vect\mu\rangle
    + \langle\vect x,\vect\mu\rangle
    + \langle\vect q-\vect\mu,\vect x\rangle .
    \label{eq:scoreDecomp}
\end{equation}
As in Lucene, only the last term is approximated: the first is computed once per query and centroid, and the second is stored exactly with the vector. OSQ is applied to the rotated residual $\mat R\vect x$, where $\mat R$ is an orthogonal matrix shared across the corpus. Since $\langle\vect q-\vect\mu,\vect x\rangle = \langle\mat R(\vect q-\vect\mu),\mat R\vect x\rangle$, the last term of \zcref{eq:scoreDecomp} is estimated by $\langle\mat R(\vect q-\vect\mu),\operatorname{quant}(\underline a,\overline a\,;\mat R\vect x)\rangle$. The estimated score is
\begin{equation}
    \begin{gathered}
    \langle\vect q,\vect v\rangle
    \approx
    \langle\vect q,\vect\mu\rangle
    + c_{\vect v}
    + \underline a\,\sigma_{\vect q}
    + \Delta\,\bigl\langle \mat R \vect q,\operatorname{code}(\underline a,\overline a\,;\mat R\vect x)\bigr\rangle ,
    \\
    \text{with}\quad
    \sigma_{\vect q} \defeq \transpose{\vect 1} \mat R\vect q ,
    \qquad
    c_{\vect v} \defeq \langle\vect x,\vect\mu\rangle - \underline a\,\transpose{\vect 1}\mat R\vect\mu - \Delta\,\bigl\langle\mat R\vect\mu,\operatorname{code}(\underline a,\overline a\,;\mat R\vect x)\bigr\rangle .
    \end{gathered}
    \label{eq:osqScore}
\end{equation}
To evaluate \zcref{eq:osqScore}, OSQ stores per vector the integer code and three floats: $\underline a$, $\Delta$ (equivalently $\overline a$), and $c_{\vect v}$; $\mat R\vect q$ and $\sigma_{\vect q}$ are computed once per query. Lucene also quantizes the query; we keep queries at full precision to isolate the effect of the database quantization.

\section{A gain family and its optimal code}\label{sec:general}

This section derives the gain family and its optimal code, and relates OSQ to them: the decoupled problem and the $\lambda$-optimal scale for a fixed code (\zcref{sec:fixedCodeScale}), the optimal code, which is the cosine-optimal quantizer, together with its link to OSQ at $\lambda=1$ (\zcref{sec:symOsqOne}), when OSQ's joint threshold-and-scale fit reduces to a pure scale (\zcref{sec:zeroThresholdSec}), and the one-bit case, where the relaxation is tight for every $\lambda$ (\zcref{sec:oneBitReduction}).

\subsection{The decoupled problem and the scale for a fixed code}\label{sec:fixedCodeScale}

The gain--shape decomposition is classical in vector quantization \citep{Sabin1984product, Gersho1992vq}. There, a vector $\vect y$ is represented by a discrete code $\vect z$, which carries its direction, and a scalar scale $s$, which carries its magnitude, and is reconstructed as $s\vect z$. For a fixed code $\vect z$, two closed-form scales are natural: the least-squares (SSE-optimal) and the norm-restoring scales,
\begin{align}
    s^{\star}_{\mathrm{ip}}(\vect y,\vect z)
    &\defeq
    \argmin_{s \in \Real} \norm{\vect{y} - s\vect{z}}{2}^2
    =
    \frac{\langle \vect{y}, \vect{z}\rangle}{\norm{\vect{z}}{2}^2} ,
    \label{eq:scaleIPopt}
    \\
    s^{\star}_{\mathrm{nr}}(\vect y,\vect z)
    &\defeq
    \frac{\norm{\vect{y}}{2}}{\norm{\vect{z}}{2}} ,
    \label{eq:scaleNorm}
\end{align}
related by $s^\star_{\mathrm{ip}}(\vect y,\vect z) = \cos\theta(\vect y,\vect z)\cdot s^\star_{\mathrm{nr}}(\vect y,\vect z)$, where $\cos\theta(\vect y,\vect z) \defeq \langle\vect y,\vect z\rangle / (\norm{\vect y}{2}\norm{\vect z}{2})$ .
Both scales are written as explicit functions of the pair $(\vect y,\vect z)$ because they are evaluated at several different pairs later on.

Every scale for a fixed code can be written as $s = \gamma\, s^\star_{\mathrm{nr}}(\vect y,\vect z)$ for a dimensionless \emph{gain} $\gamma$. Three gains recur throughout this note:
\begin{itemize}
\item $\gamma=\cos\theta(\vect y,\vect z)$, i.e.\ $s=s^\star_{\mathrm{ip}}(\vect y,\vect z)$: the orthogonal-projection gain, which minimizes the mean-squared reconstruction error and \emph{shrinks} the reconstruction's magnitude by $\cos\theta$;
\item $\gamma=1$, i.e.\ $s=s^\star_{\mathrm{nr}}(\vect y,\vect z)$: the norm-restored or \emph{stored-norm} gain, which matches $\vect y$'s magnitude exactly;
\item $\gamma=1/\cos\theta(\vect y,\vect z)$, i.e.\ $s=s^\star_{\mathrm{ip}}(\vect y,\vect z)/\cos^2\theta(\vect y,\vect z) = \norm{\vect y}{2}^2/\langle\vect y,\vect z\rangle$: the \emph{unbiased} gain, DRIVE's unbiased one-bit scale \citep{Vargaftik2021drive}, also used by RaBitQ \citep{Gao2024rabitq}.
\end{itemize}
The names refer to score estimation. Under the decomposition in \zcref{eq:scoreDecomp}, the only approximated term is $\langle\vect q-\vect\mu,\vect x\rangle = \langle\mat R(\vect q-\vect\mu), \mat R \vect x\rangle$. When $\mat R$ is Haar-random, the score-error law of \citet{Tepper2026dr} shows that, conditional on $\cos\theta$, the component of $\mat R(\vect q-\vect\mu)$ along $\mat R\vect x$ contributes exactly $\gamma\cos\theta$ times its true value to $\langle\mat R(\vect q-\vect\mu),s\vect z\rangle$, where $s\vect z$ is the reconstruction of $\mat R\vect x$, while the component orthogonal to $\mat R\vect x$ contributes zero-mean noise whose variance grows as $\gamma^2\sin^2\theta$. Because the other two terms of \zcref{eq:scoreDecomp} are exact, in expectation, the projection gain scales the approximated term by $\cos^2\theta$, the stored-norm gain by $\cos\theta$, and only $\gamma=1/\cos\theta$ makes the estimate of $\langle\vect q,\vect v\rangle$ unbiased. Scoring the reconstruction against the uncentered query, $\langle\vect q,\vect\mu+\mat R^\top s\vect z\rangle$, would apply the law to $\vect q$ instead, so the factor $\gamma\cos\theta$ would also multiply $\langle\vect x,\vect\mu\rangle$, a term that varies from candidate to candidate and that the centered decomposition keeps exact.

For a symmetric interval $[-s,s]$, $s>0$, \zcref{eq:osqQuant} has $\underline a = -s$ and $\Delta = 2s/n$, so
\begin{equation}
    \operatorname{quant}(-s,s\,;\vect y) = s\,\vect u_s ,
    \qquad
    \vect u_s \defeq \tfrac{2}{n}\operatorname{code}(-s,s\,;\vect y) - \mathbf 1 \in U^d ,
    \qquad
    U \defeq \bigl\{\tfrac{2\ell}{n} - 1 : \ell = 0,\dots,n\bigr\} .
    \label{eq:symCode}
\end{equation}
With this reconstruction applied to $\mat R\vect x$, the estimated score in \zcref{eq:osqScore} becomes
\begin{equation}
    \langle\vect q,\vect v\rangle
    \approx
    \langle\vect q,\vect\mu\rangle
    + c_{\vect v}
    + s\Bigl(\tfrac{2}{n}\bigl\langle\mat R\vect q,\operatorname{code}(-s,s\,;\mat R\vect x)\bigr\rangle - \sigma_{\vect q}\Bigr) ,
    \label{eq:gsScore}
\end{equation}
which is \zcref{eq:osqScore} with $\underline a = -s$ and $\Delta = 2s/n$. The same holds for any reconstruction $s\vect u$ with $\vect u\in U^d$ and any scale, including the decoupled pairs below, with $\operatorname{code}(-s,s\,;\mat R\vect x)$ replaced by the integer vector $\tfrac{n}{2}(\vect u+\mathbf 1)$; it stores one float fewer per vector than OSQ: $s$ and $c_{\vect v}$ instead of $\underline a$, $\Delta$, and $c_{\vect v}$.
OSQ's problem restricted to symmetric intervals is therefore $\min_{s>0}\mathcal L(\vect y - s\vect u_s)$, in which the code is tied to the scale through the rounding. Removing that tie gives the \emph{decoupled problem}
\begin{equation}
    \min_{s\in\Real,\ \vect z\in U^d} \mathcal L(\vect y - s\vect z) ,
    \label{eq:decoupled}
\end{equation}
which we solve in two steps: over the scale for a fixed code (\zcref{lem:fixedCodeScale}), and then over the code (\zcref{prop:decoupled}).

\begin{lemma}[$\lambda$-optimal scale for a fixed code]\label{lem:fixedCodeScale}
Let $\vect y \in \Real^d$ and $\lambda \in [0,1]$, fix a code $\vect u \in \Real^d$ with $\langle\vect y,\vect u\rangle > 0$, and write $C \defeq \cos\theta(\vect y,\vect u)$. The objective of \zcref{eq:decoupled} at the code $\vect u$, $s \mapsto \mathcal L(\vect y - s\vect u)$, is a strictly convex quadratic in $s$, uniquely minimized at
\begin{equation}
    s_\lambda(\vect y,\vect u)
    \defeq
    \frac{s^\star_{\mathrm{ip}}(\vect y,\vect u)}{\lambda + (1-\lambda)C^2}
    =
    \gamma_\lambda(C) \cdot s^\star_{\mathrm{nr}}(\vect y,\vect u) ,
    \label{eq:generalBitsForm}
\end{equation}
where
\begin{equation}
    \gamma_\lambda(C) \defeq \frac{C}{\lambda + (1-\lambda)C^2} .
    \label{eq:gainFamily}
\end{equation}
The minimum value is
\begin{equation}
    \norm{\vect y}{2}^2\left(1 - \frac{C^2}{\lambda + (1-\lambda)C^2}\right) .
    \label{eq:fixedCodeMin}
\end{equation}
\end{lemma}

\begin{proof}
Write $p \defeq \langle\vect y,\vect u\rangle$ and $\vect\epsilon \defeq \vect y - s\vect u$. Then $\vect y^\top\vect\epsilon = \norm{\vect y}{2}^2 - sp$ and $\norm{\vect\epsilon}{2}^2 = \norm{\vect y}{2}^2 - 2sp + s^2\norm{\vect u}{2}^2$, so the coefficient of $s^2$ in \zcref{eq:osqLoss} is $(1-\lambda)p^2/\norm{\vect y}{2}^2 + \lambda\norm{\vect u}{2}^2 > 0$. Setting the derivative to zero gives $s\bigl[(1-\lambda)p^2/\norm{\vect y}{2}^2 + \lambda\norm{\vect u}{2}^2\bigr] = p$; dividing by $\norm{\vect u}{2}^2$ yields the first form, and $s^\star_{\mathrm{ip}} = C\cdot s^\star_{\mathrm{nr}}$ the second. Substituting back, the loss at the minimizer is $\norm{\vect y}{2}^2 - sp = \norm{\vect y}{2}^2 - p^2/\bigl[(1-\lambda)p^2/\norm{\vect y}{2}^2 + \lambda\norm{\vect u}{2}^2\bigr]$, which is \zcref{eq:fixedCodeMin} after dividing numerator and denominator by $\norm{\vect y}{2}^2\norm{\vect u}{2}^2$.
\end{proof}

The gain $\gamma_\lambda(C)$ is decreasing in $\lambda$ and runs from the projection gain $\gamma_1(C) = C$, i.e.\ $s_1 = s^\star_{\mathrm{ip}}$, to the unbiased gain $\gamma_0(C) = 1/C$, i.e.\ $s_0 = s^\star_{\mathrm{nr}}/C > s^\star_{\mathrm{nr}}$, crossing the stored-norm gain $\gamma = 1$ at $\lambda = C/(1+C)$. Because $\gamma_\lambda$ depends on the vector only through $C$, the gain can be changed after encoding without touching the code, provided that $C$ and $\norm{\vect y}{2}$ are stored or can be recomputed. The lemma concerns a code that is held fixed; it says nothing about how OSQ chooses $\vect u$. At $b=1$ OSQ's code does not depend on $\lambda$ and the lemma describes OSQ exactly (\zcref{sec:oneBitReduction}); at $b>1$ the code can move with $\lambda$ (\zcref{sec:expGainCode}).

\subsection{The optimal code}\label{sec:symOsqOne}

A code $\vect u^\star \in U^d$ is \emph{cosine-optimal} for $\vect y\neq\vect 0$ if it maximizes $\cos\theta(\vect y,\vect u)$ over $U^d$ \citep{Gao2025extrabitq,Tepper2026ash,Tepper2026dr} (up to the factor $2/n$, $U$ is their mid-riser level set). It is a scalar quantizer applied at a self-consistent scale \citep{Tepper2026dr}: rounding $\vect y$ at the projection scale of its own code reproduces the code. That is, with
\begin{equation}
    s^\star \defeq s_1(\vect y,\vect u^\star) = \frac{\langle\vect y,\vect u^\star\rangle}{\norm{\vect u^\star}{2}^2} ,
    \label{eq:selfConsistent}
\end{equation}
the code $\vect u_{s^\star}$ in \zcref{eq:symCode} satisfies $\vect u_{s^\star} = \vect u^\star$. We write $\cos\theta^\star \defeq \cos\theta(\vect y,\vect u^\star) = \max_{\vect u\in U^d}\cos\theta(\vect y,\vect u)$.
At $b=1$ it is $\sign(\vect y)$.

\begin{proposition}[The decoupled problem]\label{prop:decoupled}
Let $\vect y \neq \vect 0$, $\lambda\in(0,1]$, and let $\vect u^\star$ be a cosine-optimal code. Then
\begin{equation*}
    \min_{s\in\Real,\ \vect z\in U^d} \mathcal L(\vect y - s\vect z)
    =
    \norm{\vect y}{2}^2\left(1 - \frac{\cos^2\theta^\star}{\lambda + (1-\lambda)\cos^2\theta^\star}\right) ,
\end{equation*}
attained at $\vect z = \vect u^\star$, $s = s_\lambda(\vect y,\vect u^\star)$, and the code of every minimizer is cosine-optimal up to sign. In particular, the optimal code does not depend on $\lambda$.
\end{proposition}

\begin{proof}
For a code with $\langle\vect y,\vect z\rangle \neq 0$, apply \zcref{lem:fixedCodeScale} to $\vect z$ or $-\vect z$ (the reconstructions $s\vect z$ and $(-s)(-\vect z)$ coincide): $\min_s \mathcal L(\vect y - s\vect z)$ is \zcref{eq:fixedCodeMin} with $C^2 = \cos^2\theta(\vect y,\vect z)$. For $\langle\vect y,\vect z\rangle = 0$ the minimum is $\norm{\vect y}{2}^2$, at $s=0$, which agrees with \zcref{eq:fixedCodeMin} at $C=0$. For $\lambda>0$, $C^2\mapsto C^2/(\lambda+(1-\lambda)C^2)$ is strictly increasing, so the minimum over $\vect z$ is attained exactly by the codes maximizing $\cos^2\theta(\vect y,\vect z)$; since $U^d$ is symmetric under $\vect z\mapsto-\vect z$, these are the cosine-optimal codes and their negatives.
\end{proof}

\zcref{prop:decoupled} excludes $\lambda=0$. There, the loss $\mathcal L$ in \zcref{eq:osqLoss} only measures the error component along $\vect y$, and for any code with $\langle\vect y,\vect z\rangle\neq0$ the unbiased scale $s=\norm{\vect y}{2}^2/\langle\vect y,\vect z\rangle$ makes that component vanish: every such code attains zero loss, and the loss alone does not determine the code. We break the tie with the remaining error, the component orthogonal to $\vect y$. This choice also agrees with the limit $\lambda\to0^+$.

\begin{corollary}[The decoupled problem at $\lambda=0$]\label{cor:lambdaZero}
Let $\vect y\neq\vect 0$ and let $\vect u^\star$ be a cosine-optimal code. Among the reconstructions $s\vect z$, $s\in\Real$, $\vect z\in U^d$, that minimize the loss $\mathcal L$ in \zcref{eq:osqLoss} at $\lambda=0$, i.e., those with $\langle\vect y,\vect y-s\vect z\rangle=0$,
\begin{equation*}
    \min_{\substack{s\in\Real,\ \vect z\in U^d\\ \langle\vect y,\,\vect y-s\vect z\rangle=0}} \norm{\vect y-s\vect z}{2}^2 = \norm{\vect y}{2}^2\tan^2\theta^\star ,
\end{equation*}
attained at $\vect z=\vect u^\star$ and $s=s_0(\vect y,\vect u^\star)=\norm{\vect y}{2}^2/\langle\vect y,\vect u^\star\rangle$, and the code of every minimizer is cosine-optimal up to sign. This minimizer is also the limit, as $\lambda\to0^+$, of the minimizer of \zcref{prop:decoupled}.
\end{corollary}

\begin{proof}
The constraint $\langle\vect y,\vect y-s\vect z\rangle=0$ requires $\langle\vect y,\vect z\rangle\neq0$ and $s=\norm{\vect y}{2}^2/\langle\vect y,\vect z\rangle$. Then
$\norm{\vect y-s\vect z}{2}^2=\norm{\vect y}{2}^2-2s\langle\vect y,\vect z\rangle+s^2\norm{\vect z}{2}^2=\norm{\vect y}{2}^2\bigl(1/\cos^2\theta(\vect y,\vect z)-1\bigr)$,
which is strictly decreasing in $\cos^2\theta(\vect y,\vect z)$. As in the proof of \zcref{prop:decoupled}, it is minimized exactly by the cosine-optimal codes and their negatives, with value $\norm{\vect y}{2}^2\tan^2\theta^\star$. For the limit, \zcref{prop:decoupled} gives the code $\vect u^\star$ for every $\lambda>0$, and $s_\lambda(\vect y,\vect u^\star)=\gamma_\lambda(\cos\theta^\star)\,s^\star_{\mathrm{nr}}(\vect y,\vect u^\star)\to s^\star_{\mathrm{nr}}(\vect y,\vect u^\star)/\cos\theta^\star=s_0(\vect y,\vect u^\star)$ as $\lambda\to0^+$, since $\cos\theta^\star>0$.
\end{proof}

With the unbiased gain, the error orthogonal to $\vect y$ is exactly what becomes noise in the estimated scores: by the score-error law, its variance grows as $\gamma^2\sin^2\theta=\tan^2\theta$ (\zcref{sec:fixedCodeScale}). The corollary therefore says that, among gain--shape estimators with the unbiased gain, the cosine-optimal code minimizes the noise; this is the combination used by extended RaBitQ \citep{Gao2025extrabitq}. Together with \zcref{prop:decoupled}, the cosine-optimal code is optimal for every $\lambda\in[0,1]$, with ties at $\lambda=0$ broken by the orthogonal error.

The decoupled problem in \zcref{eq:decoupled} relaxes OSQ's problem restricted to symmetric intervals, $\min_{s>0}\mathcal L(\vect y - s\vect u_s)$, by optimizing the scale independently of the code; its minimum is therefore never larger. At $\lambda=1$ the two minima coincide:

\begin{lemma}[Symmetric OSQ at $\lambda=1$ is the cosine-optimal quantizer]\label{lem:symOsqOne}
Let $\vect y \neq \vect 0$, let $\vect u^\star$ be a cosine-optimal code, and let $\lambda=1$, so that the loss in \zcref{eq:osqLoss} is $\mathcal L(\vect\epsilon) = \norm{\vect\epsilon}{2}^2$. Then
\begin{equation*}
    \min_{s>0} \norm{\vect y - \operatorname{quant}(-s,s\,;\vect y)}{2}^2 = \norm{\vect y}{2}^2\bigl(1-\cos^2\theta^\star\bigr) ,
\end{equation*}
the minimum is attained at a scale whose code is $\vect u^\star$ and whose reconstruction is $s_1(\vect y,\vect u^\star)\,\vect u^\star$ (the projection gain of \zcref{lem:fixedCodeScale}), and the code of every minimizer is cosine-optimal.
\end{lemma}

\begin{proof}
For any $s>0$, $\norm{\vect y - s\vect u_s}{2}^2 \geq \min_{t\in\Real}\norm{\vect y - t\vect u_s}{2}^2 = \norm{\vect y}{2}^2\bigl(1-\cos^2\theta(\vect y,\vect u_s)\bigr) \geq \norm{\vect y}{2}^2(1-\cos^2\theta^\star)$. For the converse, by the self-consistency in \zcref{eq:selfConsistent}, $\vect u_{s^\star} = \vect u^\star$, and then $s^\star\vect u^\star$ is the least-squares reconstruction along $\vect u^\star$, so both inequalities are equalities. Any minimizer must make both inequalities tight, so its code attains $\cos\theta^\star$.
\end{proof}

The lemma concerns the exact minimizer of the symmetric problem; OSQ itself takes a few coordinate-descent steps from a fixed initialization and need not reach it. It starts, for every vector and every $\lambda$, from the symmetric interval $[-g_b\widehat\sigma,\,g_b\widehat\sigma]$, with $\widehat\sigma \defeq \norm{\vect y}{2}/\sqrt d$, where $g_b$ (Lucene's \texttt{MINIMUM\_MSE\_GRID}) is the outermost level of Max's mean-squared-error-optimal uniform quantizer for a standard Gaussian source \citep{Max1960quant}. \citet{Tepper2026dr} show that, as $d\to\infty$, the scale of the cosine-optimal quantizer for a Haar-rotated vector converges to this same Gaussian-optimal scale, so at $\lambda=1$ OSQ starts near the optimum of the lemma. At $\lambda<1$, \zcref{lem:fixedCodeScale} still gives the optimal scale for any fixed code, but the coupled problem trades the code against the gain, so its optimal code can differ from $\vect u^\star$.

\subsection{Zero threshold}\label{sec:zeroThresholdSec}

OSQ fits two parameters per vector, the interval endpoints, while \zcref{lem:fixedCodeScale} optimizes a single scale. The affine reconstruction in \zcref{eq:osqQuant} can be written as
\begin{equation}
    \operatorname{quant}(\underline a,\overline a\,;\vect y) = m\mathbf 1 + s\vect u ,
    \qquad
    m \defeq \tfrac{\underline a+\overline a}{2} ,
    \quad
    s \defeq \tfrac{\overline a-\underline a}{2} ,
    \quad
    \vect u \defeq \tfrac{2}{n}\operatorname{code}(\underline a,\overline a\,;\vect y) - \mathbf 1 \in U^d ,
    \label{eq:thresholdScale}
\end{equation}
so the symmetric intervals of \zcref{sec:fixedCodeScale} are those with zero threshold, $m=0$. For a fixed code, the following lemma gives conditions under which $m=0$ is a stationary point of the two-parameter fit for that code.

\begin{lemma}[Zero threshold]\label{lem:zeroThreshold}
Let $\vect y\neq\vect 0$, $\lambda\in[0,1]$, fix a code $\vect u$ with $\langle\vect y,\vect u\rangle>0$, and let $f(m,s) \defeq \mathcal L(\vect y - m\mathbf 1 - s\vect u)$. If $\langle\vect y,\mathbf 1\rangle = 0$ and $\langle\vect u,\mathbf 1\rangle = 0$, then $(m,s) = (0, s_\lambda(\vect y,\vect u))$ is a stationary point of $f$.
\end{lemma}

\begin{proof}
With $\vect\epsilon \defeq \vect y - m\mathbf 1 - s\vect u$, $\partial f/\partial m = -2(1-\lambda)\langle\vect y,\vect\epsilon\rangle\langle\vect y,\mathbf 1\rangle/\norm{\vect y}{2}^2 - 2\lambda\langle\mathbf 1,\vect\epsilon\rangle$. The first term vanishes because $\langle\vect y,\mathbf 1\rangle=0$, and at $m=0$ the second does too, since $\langle\mathbf 1,\vect\epsilon\rangle = \langle\vect y,\mathbf 1\rangle - s\langle\vect u,\mathbf 1\rangle = 0$. At $m=0$, $f(0,s) = \mathcal L(\vect y - s\vect u)$, whose derivative in $s$ vanishes at $s_\lambda(\vect y,\vect u)$ by \zcref{lem:fixedCodeScale}.
\end{proof}

Neither condition holds exactly in general. The first can be enforced by removing each vector's coordinate mean; the second is a condition on the code, which centering does not force. After a Haar-random rotation, both inner products are $O(\sqrt d)$ rather than $O(d)$, so the threshold is small relative to the scale; \zcref{sec:expOneBit} measures it.

\subsection{One bit}\label{sec:oneBitReduction}

At $b=1$ ($n=1$), we have $U=\{-1,1\}$ and the symmetric code in \zcref{eq:symCode} is $\vect u_s = \sign(\vect y)$ for every $s>0$: each coordinate goes to the nearer of $\pm s$. With a zero threshold, OSQ's reconstruction is therefore
\begin{equation}
    \widehat{\vect y} = h\,\sign(\vect y) ,
    \qquad
    h \defeq \tfrac{\overline a-\underline a}{2} ,
    \label{eq:oneBitRecon}
\end{equation}
exactly the sign-code template of DRIVE \citep{Vargaftik2021drive}, with code $\sign(\vect y)$ and scale $h$. Because the code does not depend on the scale, the rounding no longer ties them together.

\begin{corollary}[$\lambda$-optimal $1$-bit half-range]\label{cor:oneBitScale}
Let $b=1$, $\vect y\neq\vect 0$ and $\lambda\in[0,1]$. Under \zcref{eq:oneBitRecon}, OSQ's loss in \zcref{eq:osqLoss} is minimized over the half-range at $h = s_\lambda(\vect y,\sign(\vect y))$, where
\begin{equation}
    s_\lambda(\vect y,\sign(\vect y))
    =
    \frac{\norm{\vect y}{1}/d}{\lambda + (1-\lambda)\cos^2\theta(\vect y,\sign(\vect y))} ,
    \qquad
    \cos\theta(\vect y,\sign(\vect y)) = \frac{\norm{\vect y}{1}}{\norm{\vect y}{2}\sqrt d} .
    \label{eq:hOfLambda}
\end{equation}
For $\lambda\in(0,1]$ this is also the minimum of the decoupled problem in \zcref{eq:decoupled}: at one bit, the relaxation is tight for every $\lambda$.
\end{corollary}

\begin{proof}
Since $\vect u_s = \sign(\vect y)$ for every $s$, the symmetric problem is the fixed-code problem of \zcref{lem:fixedCodeScale} with $\vect u=\sign(\vect y)$, for which $\langle\vect y,\vect u\rangle = \norm{\vect y}{1} > 0$ and $\norm{\vect u}{2}^2 = d$. Over $\{-1,1\}^d$ all codes have norm $\sqrt d$, so the cosine-optimal code maximizes $\langle\vect y,\vect u\rangle$ and is $\sign(\vect y)$; \zcref{prop:decoupled} then gives the same minimum for the decoupled problem.
\end{proof}

In particular, $s_1(\vect y,\sign(\vect y)) = \norm{\vect y}{1}/d$, and $s_0(\vect y,\sign(\vect y)) = \norm{\vect y}{2}^2/\norm{\vect y}{1}$ is the unbiased one-bit scale of DRIVE \citep{Vargaftik2021drive}.

\zcref{cor:oneBitScale} concerns the problem with the threshold fixed at zero (\zcref{lem:zeroThreshold}); OSQ's optimization algorithm fits both endpoints $(\underline a,\overline a)$ jointly. \zcref{sec:expMatched,sec:expOneBit} verify empirically that the two nearly coincide, because the threshold sits very close to zero.

\section{Experiments}\label{sec:experiments}


\paragraph{Datasets.} We use the embedding datasets of the VIBE benchmark \citep{Jaasaari2025vibe}, listed in \zcref{tab:datasets}: ten with in-distribution queries and six with out-of-distribution queries, which come from a different distribution than the corpus. Datasets scored by cosine similarity are $L_2$-normalized, corpus and queries alike; the inner-product datasets are used as is. The two cqadupstack datasets aggregate token embeddings into a single vector per document (LEMUR and MUVERA); we treat them as embeddings. VIBE's two attention datasets, llama-128-ip and yi-128-ip, hold attention keys and queries rather than embeddings. They fall outside the scope of this note, vector search over embeddings, and are reported in \zcref{app:attention}. We do not use agnews-mxbai-1024-euclidean, VIBE's only dataset scored by Euclidean distance, since this note concerns inner-product and cosine scoring.

\begin{table}[t]
\centering
\caption{The 16 VIBE embedding datasets used in the main results: query distribution (ID: in-distribution, OOD: out-of-distribution), dimension $d$, corpus size $N$, number of $k$-means clusters, and similarity.}
\label{tab:datasets}
\begin{tabular}{llrrrl}
\toprule
dataset & queries & $d$ & $N$ & clusters & similarity \\
\midrule
arxiv-nomic           & ID  &  768 &  1{,}344{,}643 & 1160 & cosine \\
dpr-jina              & ID  &  768 & 20{,}969{,}760 & 4579 & cosine \\
glove                 & ID  &  200 &  1{,}192{,}514 & 1092 & cosine \\
gooaq-distilroberta   & ID  &  768 &  1{,}475{,}024 & 1215 & cosine \\
imagenet-clip         & ID  &  512 &  1{,}281{,}167 & 1132 & cosine \\
inaturalist-resnet    & ID  & 2048 &    499{,}000 &  706 & cosine \\
landmark-dino         & ID  &  768 &    760{,}757 &  872 & cosine \\
landmark-nomic        & ID  &  768 &    760{,}757 &  872 & cosine \\
msmarco-qwen          & ID  & 1024 &  8{,}840{,}823 & 2973 & cosine \\
yahoo-minilm          & ID  &  384 &    677{,}305 &  823 & cosine \\
\addlinespace
cqadupstack-lemur     & OOD & 2048 &    457{,}149 &  676 & inner product \\
cqadupstack-muvera    & OOD & 5120 &    457{,}149 &  676 & inner product \\
hotpotqa-harrier      & OOD &  640 &  5{,}233{,}329 & 2288 & cosine \\
imagenet-align        & OOD &  640 &  1{,}281{,}167 & 1132 & cosine \\
laion-clip            & OOD &  512 &  1{,}000{,}448 & 1000 & cosine \\
yandex                & OOD &  200 &  1{,}000{,}000 & 1000 & cosine \\
\bottomrule
\end{tabular}
\end{table}

\paragraph{Pipeline.} For each dataset, $\vect\mu$ is the vector's centroid from Euclidean $k$-means \citep{Jegou2011pq} with $\mathrm{round}(\sqrt N)$ clusters (Lloyd's algorithm, $20$ iterations, trained with FAISS on a uniform sample of $256$ vectors per cluster, then all $N$ vectors assigned). The clustering is computed once and shared by every experiment. Each residual $\vect x = \vect v - \vect\mu$ is rotated by a Haar-random orthogonal matrix $\mat R$ shared across the corpus. OSQ fits its interval as in Lucene, with five coordinate-descent steps from the initialization described in \zcref{sec:symOsqOne}. At $\lambda=0$ the linear system that each step solves is singular, so we use its limit as $\lambda\to0^+$. Gain--shape stores the cosine-optimal code, found exactly by scanning the critical scales of the grid \citep{Gao2025extrabitq,Tepper2026dr}, with the gain $\gamma_\lambda$ of \zcref{eq:gainFamily}. Every query is scored against every corpus vector with \zcref{eq:osqScore} or \zcref{eq:gsScore}, with no cluster probing, so recall reflects quantization alone.

\paragraph{Protocol.} We test $b\in\{1,2,4\}$ bits per dimension and three rotation seeds; the clustering is the same for all seeds. For OSQ, $\lambda$ runs over $\{0,0.1,\dots,1\}$ at seed $0$ and over $\{0,0.1,0.5,1\}$ at seeds $1$ and $2$. Gain--shape encodes each vector once per seed and takes $\lambda\in\{0,0.05,\dots,1\}$, plus the stored-norm gain, at all three seeds. Comparisons between the two methods use only the values of $\lambda$ that both share. We report recall@10 over the $1000$ test queries of each dataset. Differences between two configurations are paired by query, with $95\%$ confidence intervals from $2000$ bootstrap resamples of the queries, drawn with a fixed random seed per comparison. When results are pooled over the three rotation seeds, the $3000$ query--seed pairs are resampled together. When a method is compared at its own best $\lambda$, $\lambda$ is selected by 2-fold cross-fitting: it is chosen on one half of the queries and evaluated on the other, and the two halves are then swapped.

\subsection{Gain--shape versus OSQ at matched \texorpdfstring{$\lambda$}{λ}}\label{sec:expMatched}

\begin{figure}[t]
\centering
\includegraphics[width=\textwidth]{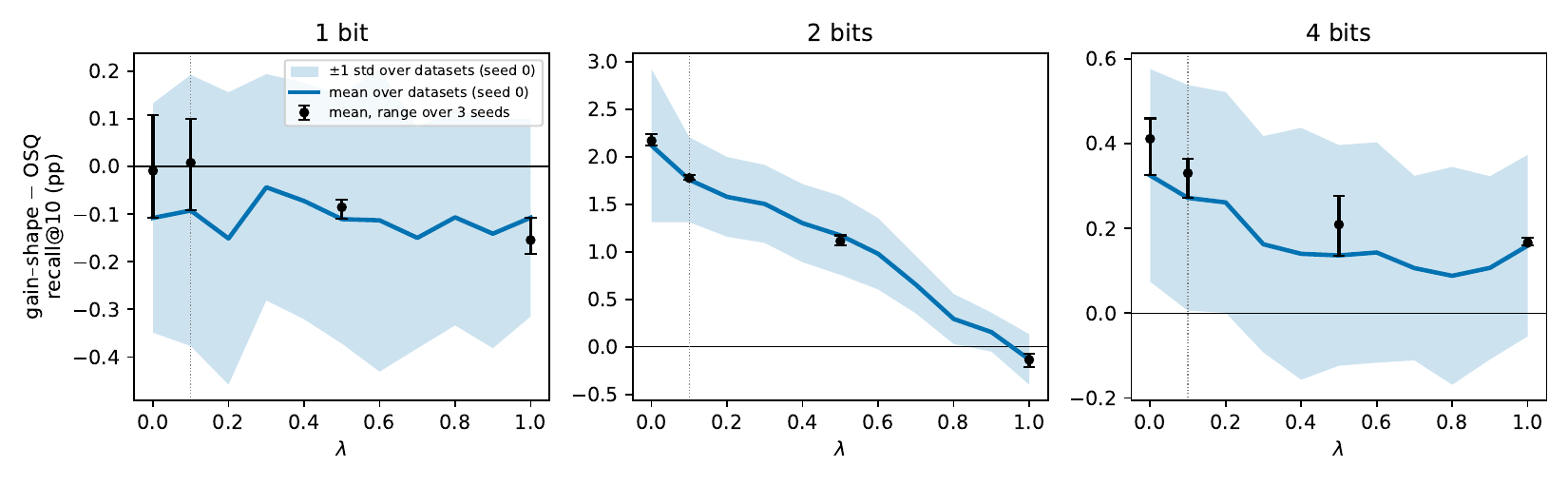}
\caption{Fixing the code and choosing only the gain matches OSQ at one bit, and beats it at two bits for every $\lambda<1$, by up to $2.2$ points; at four bits the gap is small. Recall@10 of gain--shape (cosine-optimal code, gain $\gamma_\lambda$ from \zcref{eq:gainFamily}) minus recall@10 of OSQ at the same $\lambda$, in percentage points, on the 16 VIBE embedding datasets. Line: mean over datasets; band: $\pm1$ standard deviation over datasets (rotation seed 0, $\lambda\in\{0,0.1,\dots,1\}$). Points: mean over datasets and over three rotation seeds at $\lambda\in\{0,0.1,0.5,1\}$; bars: range over the three seeds. Dotted vertical line: Lucene's default $\lambda=0.1$.}
\label{fig:matchedLambda}
\end{figure}

\begin{figure}[t]
\centering
\includegraphics[width=\textwidth]{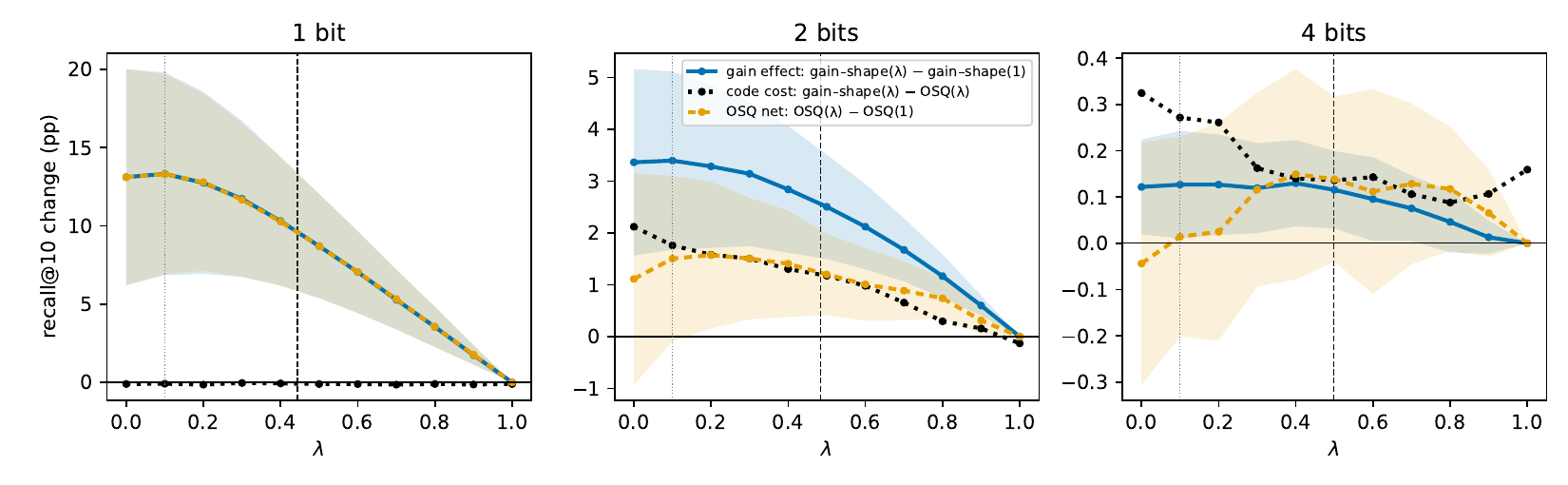}
\caption{A smaller $\lambda$ helps through the gain, by up to $13$ points at one bit and $3.4$ at two, but at two bits it also degrades OSQ's code, so OSQ's best $\lambda$ is a compromise; with the code fixed, gain--shape keeps the full gain effect. How $\lambda$ changes recall@10, relative to $\lambda=1$, in percentage points (16 VIBE embedding datasets, rotation seed 0; lines: mean over datasets; bands: $\pm1$ standard deviation over datasets). Gain effect: gain--shape at $\lambda$ minus gain--shape at $\lambda=1$; the code is fixed and only the gain changes. OSQ net: OSQ at $\lambda$ minus OSQ at $\lambda=1$. Code cost: gain--shape minus OSQ at the same $\lambda$, the recall OSQ gives up because its code moves with $\lambda$ (its spread over datasets is shown in \zcref{fig:matchedLambda}). The three satisfy OSQ net $=$ gain effect $-$ code cost $+$ code cost at $\lambda=1$. At one bit the code cost is close to zero, so the gain-effect and OSQ-net curves and their bands nearly coincide. Dashed line: the stored-norm gain of gain--shape, $\lambda=C/(1+C)$ with $C$ the mean cosine at that bit depth ($\lambda=0$ is the unbiased gain and $\lambda=1$ the projection gain); dotted line: Lucene's default $\lambda=0.1$.}
\label{fig:gainCodeDecomposition}
\end{figure}

\zcref{fig:matchedLambda} compares the two methods at the same $\lambda$. They differ in how they treat the code: gain--shape keeps the cosine-optimal code for every $\lambda$ and only changes the gain $\gamma_\lambda$, while OSQ refits its interval for each $\lambda$, and with it its rounding thresholds. The numbers below pool the three rotation seeds at $\lambda\in\{0,0.1,0.5,1\}$; significance refers to the paired bootstrap of \zcref{sec:experiments}.

At one bit, the two methods tie at every $\lambda$: the mean difference over datasets lies between $-0.15$ and $+0.01$ points, and gain--shape is significantly better on no dataset. This is the empirical counterpart of \zcref{cor:oneBitScale}: at one bit the relaxation is tight, so OSQ at weight $\lambda$ is, up to its threshold, the sign code with gain $\gamma_\lambda$. The remaining differences are small and in OSQ's favor, largest at $\lambda=1$. Its interval need not be symmetric, and at one bit its reconstruction reaches a slightly higher mean cosine than the sign code, $0.799$ against $0.798$ (\zcref{sec:expGainCode,sec:expOneBit}).

At two bits, the methods tie at $\lambda=1$ (mean $-0.14$ points), as \zcref{lem:symOsqOne} predicts: there the exact optimum of symmetric OSQ is the cosine-optimal quantizer. Below $\lambda=1$, gain--shape pulls ahead, and the gap grows as $\lambda$ decreases: $+1.11$ points at $\lambda=0.5$, $+1.78$ at Lucene's default $\lambda=0.1$, and $+2.17$ at $\lambda=0$. The gain is positive on all 16 datasets at each of these three values, and significant on 14, 16, and 16 of them. \zcref{sec:expGainCode} traces the gap to OSQ's code.

At four bits, the gap is small at every $\lambda$, from $+0.17$ points at $\lambda=1$ to $+0.41$ at $\lambda=0$. It is positive on 13 to 16 datasets and significant on 8 to 12, with no significant loss. The cosine between a vector and its code is close to $1$ at this depth (\zcref{eq:cosThetaLimit}), so $\gamma_\lambda(C)$ is close to $1$ for every $\lambda$ and there is little for $\lambda$ to change.

\subsection{What \texorpdfstring{$\lambda$}{λ} changes: gain and code}\label{sec:expGainCode}

\zcref{fig:matchedLambda} compares the methods at the same $\lambda$ but does not show which $\lambda$ is best for each. \zcref{fig:gainCodeDecomposition} answers that, relative to $\lambda=1$, by splitting OSQ's change in recall into two parts: the gain effect, measured on gain--shape, whose code does not change with $\lambda$, and the code cost, the recall OSQ gives up because its code does. The numbers in this subsection are means over the 16 datasets at seed $0$.

At one bit the whole effect of $\lambda$ is the gain. Lowering $\lambda$ from $1$ to $0.1$ raises OSQ's recall@10 by $13.3$ points, and the gain effect accounts for all of it: the code cost stays within $0.15$ points of zero at every $\lambda$. A smaller $\lambda$ is better here because it moves the gain from the projection gain towards the unbiased one (\zcref{sec:expWhichGain}). The wide bands show that the size of this effect varies across datasets (\zcref{sec:datasetDependence}).

At two bits the gain effect is still there, $+3.4$ points at $\lambda\le0.1$, but OSQ gives part of it back through its code: the code cost grows from $0$ at $\lambda=1$ to $+1.2$ points at $\lambda=0.5$, $+1.8$ at $\lambda=0.1$, and $+2.1$ at $\lambda=0$. OSQ's net gain therefore peaks at $+1.6$ points around $\lambda=0.2$ and falls to $+1.1$ at $\lambda=0$: its best $\lambda$ is a compromise between a better gain and a worse code, and it varies across datasets, from $0$ to $0.8$. Gain--shape avoids the compromise and collects the full gain effect. At four bits both parts are small: the gain effect stays below $0.15$ points and OSQ's net change between $-0.05$ and $+0.15$.

\begin{table}[t]
\centering
\caption{The cosine-optimal code's cosine is set by the bit depth and matches its Gaussian limit; OSQ's code matches it at $\lambda=1$, but at two bits it degrades as $\lambda$ decreases, with $14\%$ of its levels changing by $\lambda=0$. Mean cosine between a vector and its reconstruction, averaged over the 16 embedding datasets (rotation seed $0$): the limit $\cos\theta_b$ of \zcref{eq:cosThetaLimit}, the cosine-optimal code, and OSQ at four values of $\lambda$. Right: percentage of coordinates whose OSQ code at $\lambda$ equals its code at $\lambda=1$ (not measured at four bits).}
\label{tab:codeShape}
\begin{tabular}{crrrrrrrrr}
\toprule
& & & \multicolumn{4}{c}{OSQ, $\cos\theta$} & \multicolumn{3}{c}{OSQ, agreement with $\lambda=1$ (\%)} \\
\cmidrule(lr){4-7}\cmidrule(lr){8-10}
$b$ & $\cos\theta_b$ & cosine-optimal & $\lambda=1$ & $0.5$ & $0.1$ & $0$ & $\lambda=0.5$ & $0.1$ & $0$ \\
\midrule
1 & 0.7979 & 0.7982 & 0.7993 & 0.7992 & 0.7990 & 0.7988 & 99.5 & 99.3 & 99.2 \\
2 & 0.9387 & 0.9390 & 0.9396 & 0.9387 & 0.9339 & 0.9289 & 95.6 & 89.6 & 86.0 \\
4 & 0.9942 & 0.9944 & 0.9944 & 0.9944 & 0.9943 & 0.9943 & -- & -- & -- \\
\bottomrule
\end{tabular}
\end{table}

The code cost comes from the tie between OSQ's thresholds and its scale. At small $\lambda$ the loss in \zcref{eq:osqLoss} favors a larger reconstruction scale, and since OSQ's interval sets both, it also widens the rounding thresholds, so the code captures the vector's direction less well. The mean cosine between a vector and OSQ's reconstruction measures this directly (\zcref{tab:codeShape}). At two bits it falls from $0.940$ at $\lambda=1$ to $0.929$ at $\lambda=0$, while the cosine-optimal code stays at $0.939$ for every $\lambda$; at one and four bits OSQ's cosine changes by less than $0.001$ over the whole range of $\lambda$. The code itself moves accordingly: at two bits, the share of coordinates that keep the level they have at $\lambda=1$ drops to $95.6\%$ at $\lambda=0.5$, $89.6\%$ at $\lambda=0.1$, and $86.0\%$ at $\lambda=0$ (means over the 16 datasets, seed $0$), against $99.2\%$ or more at one bit.

For the cosine-optimal quantizer on the uniform $b$-bit grid applied to a Haar-rotated vector, \citet{Tepper2026dr} show that the expected cosine between the vector and its code converges, as $d\to\infty$, to
\begin{equation}
    \cos\theta_b \defeq \sqrt{1-D^{\mathrm U}_b} ,
    \label{eq:cosThetaLimit}
\end{equation}
where $D^{\mathrm U}_b$ is the mean-squared error of Max's optimal uniform quantizer for a standard Gaussian \citep{Max1960quant}. \citet{Tepper2026dr} also give the $1/d$ correction to this limit and, at $b=1$, the exact value at every $d$ (\zcref{eq:haarCos}).
These limits, $0.798$, $0.939$, and $0.994$ at $b=1,2,4$, match our measurements (\zcref{tab:codeShape}): averaged over the 16 datasets, the cosine-optimal code reaches $0.798$, $0.939$, and $0.994$, and OSQ at $\lambda=1$ reaches $0.799$, $0.940$, and $0.994$, with every dataset within $0.004$ of these means. The cosine is a property of the bit depth, not of the dataset, so the gain family $\gamma_\lambda(\cos\theta)$ is, in effect, the same function of $\lambda$ on every dataset; what differs across datasets is how much a given gain helps recall.

\subsection{OSQ at one bit}\label{sec:expOneBit}

\zcref{cor:oneBitScale} assumes a threshold at zero, while OSQ fits both endpoints of its interval. This subsection checks, on every dataset at seed $0$, that OSQ's one-bit fit is close to the setting of the corollary; \zcref{tab:oneBit} lists the per-dataset values at $\lambda=0.1$.

\begin{table}[t]
\centering
\small
\caption{At one bit, OSQ is the sign code with the closed-form gain of \zcref{cor:oneBitScale}, up to a small threshold: on every dataset its half-range is within $0.3\%$ of the closed form, its threshold shrinks with $d$, and the cosine matches its exact value. Per dataset (rotation seed $0$), sorted by dimension $d$. Standard deviations of $\langle\mat R\vect x,\mathbf 1\rangle/\norm{\vect x}{2}$ and $\langle\sign(\mat R\vect x),\mathbf 1\rangle/\sqrt d$, the two quantities of \zcref{lem:zeroThreshold} (their means are within $0.02$ of zero). At $\lambda=0.1$: mean $|t|/h$; percentage of coordinates whose bit equals the bit at $\lambda=1$; mean ratio of OSQ's half-range to the closed form $s_{0.1}(\mat R\vect x,\sign(\mat R\vect x))$ of \zcref{cor:oneBitScale}. Last two columns: measured mean of $\cos\theta(\mat R\vect x,\sign(\mat R\vect x))$ and its exact value \zcref{eq:haarCos}.}
\label{tab:oneBit}
\begin{tabular}{lrrrrrrrr}
\toprule
& & \multicolumn{2}{c}{std, \zcref{lem:zeroThreshold}} & \multicolumn{3}{c}{OSQ, $\lambda=0.1$} & \multicolumn{2}{c}{$\cos\theta$} \\
\cmidrule(lr){3-4}\cmidrule(lr){5-7}\cmidrule(lr){8-9}
dataset & $d$ & $\langle\mat R\vect x,\mathbf 1\rangle$ & $\langle\sign,\mathbf 1\rangle$ & $|t|/h$ & agree.\ (\%) & $h/s_{0.1}$ & measured & exact \\
\midrule
glove                & 200 & 1.00 & 1.00 & 0.100 & 98.8 & 0.9973 & 0.7988 & 0.7989 \\
yandex               & 200 & 1.01 & 1.01 & 0.101 & 98.7 & 0.9972 & 0.7988 & 0.7989 \\
yahoo-minilm         & 384 & 1.00 & 1.00 & 0.072 & 99.1 & 0.9986 & 0.7984 & 0.7984 \\
imagenet-clip        & 512 & 0.98 & 0.98 & 0.061 & 99.2 & 0.9990 & 0.7982 & 0.7983 \\
laion-clip           & 512 & 1.01 & 1.01 & 0.063 & 99.2 & 0.9989 & 0.7982 & 0.7983 \\
hotpotqa-harrier     & 640 & 0.98 & 0.99 & 0.055 & 99.3 & 0.9992 & 0.7982 & 0.7982 \\
imagenet-align       & 640 & 0.97 & 0.98 & 0.055 & 99.3 & 0.9992 & 0.7981 & 0.7982 \\
arxiv-nomic          & 768 & 1.09 & 1.06 & 0.053 & 99.3 & 0.9990 & 0.7981 & 0.7981 \\
dpr-jina             & 768 & 1.02 & 1.01 & 0.051 & 99.4 & 0.9992 & 0.7981 & 0.7981 \\
gooaq-distilroberta  & 768 & 1.00 & 1.00 & 0.051 & 99.4 & 0.9993 & 0.7981 & 0.7981 \\
landmark-dino        & 768 & 1.05 & 1.03 & 0.052 & 99.3 & 0.9991 & 0.7981 & 0.7981 \\
landmark-nomic       & 768 & 0.91 & 0.94 & 0.048 & 99.4 & 0.9995 & 0.7982 & 0.7981 \\
msmarco-qwen         & 1024 & 1.00 & 1.00 & 0.044 & 99.5 & 0.9995 & 0.7981 & 0.7981 \\
cqadupstack-lemur    & 2048 & 1.00 & 1.00 & 0.031 & 99.6 & 0.9997 & 0.7980 & 0.7980 \\
inaturalist-resnet   & 2048 & 0.95 & 0.96 & 0.030 & 99.6 & 0.9998 & 0.7980 & 0.7980 \\
cqadupstack-muvera   & 5120 & 1.02 & 1.01 & 0.019 & 99.8 & 0.9999 & 0.7979 & 0.7979 \\
\bottomrule
\end{tabular}
\end{table}

The two conditions of \zcref{lem:zeroThreshold} hold approximately. After the rotation, $\langle\mat R\vect x,\mathbf 1\rangle/\norm{\vect x}{2}$ and $\langle\sign(\mat R\vect x),\mathbf 1\rangle/\sqrt d$ have mean within $0.02$ of zero and standard deviation between $0.91$ and $1.09$ on every dataset. Both inner products are therefore of order $\sqrt d$, small next to the $O(d)$ terms they perturb, as \zcref{sec:zeroThresholdSec} anticipates.

Write $t\defeq(\underline a+\overline a)/2$ for OSQ's one-bit threshold and $h\defeq(\overline a-\underline a)/2$ for its half-range. The ratio $t/h$ has mean within $2\times10^{-4}$ of zero at every $\lambda$, and $|t|/h$ is small and shrinks with the dimension, from about $0.10$ at $d=200$ to $0.02$ at $d=5120$, consistent with a threshold of order $1/\sqrt d$ relative to the half-range. Consequently OSQ's one-bit code barely depends on $\lambda$: on average over the datasets, $99.2\%$ of coordinates at $\lambda=0$ keep the bit they have at $\lambda=1$, and at least $98.5\%$ on every dataset.

OSQ's fitted half-range matches the closed form $s_\lambda(\mat R\vect x,\sign(\mat R\vect x))$ of \zcref{cor:oneBitScale}: the ratio $h/s_\lambda$ averages between $0.998$ and $1.002$ at every $\lambda$, and its mean absolute deviation from $1$ is at most $0.7\%$ on any dataset. At one bit, OSQ at weight $\lambda$ is thus, vector by vector, the sign code with the gain $\gamma_\lambda$, which is why the two methods tie in \zcref{fig:matchedLambda}.

For the sign code, $\cos\theta(\mat R\vect x,\sign(\mat R\vect x)) = \norm{\mat R\vect x}{1}/(\norm{\vect x}{2}\sqrt d)$, and under a Haar-random rotation its mean is known exactly \citep{Tepper2026dr}:
\begin{equation}
    \mathbb E[\cos\theta] = \frac{\sqrt d\,\Gamma(d/2)}{\sqrt\pi\,\Gamma\bigl(\tfrac{d+1}{2}\bigr)}
    \;\xrightarrow[d\to\infty]{}\; \sqrt{2/\pi} \approx 0.7979 .
    \label{eq:haarCos}
\end{equation}
The measured mean matches \zcref{eq:haarCos} to within $10^{-4}$ on every dataset, from $0.7979$ at $d=5120$ to $0.7989$ at $d=200$. At one bit the cosine, and with it the whole gain family $\gamma_\lambda(\cos\theta)$, depends on the dimension alone.

\subsection{Each method at its best \texorpdfstring{$\lambda$}{λ}}\label{sec:expBest}

\begin{table}[t]
\centering
\caption{With each method at its own best $\lambda$, gain--shape ties OSQ at one bit and is ahead at two bits on all 16 datasets, by $1.6$ points on average (significantly on 14), and at four bits on 15 datasets, by $0.25$ points. Each method at its own best $\lambda\in\{0,0.1,0.5,1\}$, chosen by 2-fold cross-fitting and pooled over three rotation seeds. OSQ: recall@10 of OSQ (\%). $\Delta$: recall@10 of gain--shape minus OSQ, in percentage points; $^{*}$: the $95\%$ bootstrap interval excludes zero.}
\label{tab:bestLambda}
\begin{tabular}{lrrrrrr}
\toprule
& \multicolumn{2}{c}{1 bit} & \multicolumn{2}{c}{2 bits} & \multicolumn{2}{c}{4 bits} \\
\cmidrule(lr){2-3}\cmidrule(lr){4-5}\cmidrule(lr){6-7}
dataset & OSQ & $\Delta$ & OSQ & $\Delta$ & OSQ & $\Delta$ \\
\midrule
arxiv-nomic          & 79.9 & $+0.09\phantom{^{*}}$ & 87.9 & $+1.57^{*}$ & 96.3 & $+0.25^{*}$ \\
dpr-jina             & 79.3 & $-0.09\phantom{^{*}}$ & 87.6 & $+1.62^{*}$ & 96.2 & $+0.37^{*}$ \\
glove                & 42.8 & $-0.41^{*}$ & 67.1 & $+0.36\phantom{^{*}}$ & 89.4 & $+0.08\phantom{^{*}}$ \\
gooaq-distilroberta  & 85.3 & $+0.19\phantom{^{*}}$ & 90.9 & $+1.47^{*}$ & 97.1 & $+0.40^{*}$ \\
imagenet-clip        & 74.9 & $+0.17\phantom{^{*}}$ & 84.4 & $+2.32^{*}$ & 95.3 & $+0.31^{*}$ \\
inaturalist-resnet   & 86.0 & $-0.01\phantom{^{*}}$ & 91.4 & $+1.51^{*}$ & 97.3 & $+0.09\phantom{^{*}}$ \\
landmark-dino        & 74.7 & $-0.18\phantom{^{*}}$ & 85.1 & $+1.55^{*}$ & 95.1 & $+0.32^{*}$ \\
landmark-nomic       & 83.0 & $+0.13\phantom{^{*}}$ & 89.1 & $+2.00^{*}$ & 96.5 & $+0.52^{*}$ \\
msmarco-qwen         & 83.3 & $+0.05\phantom{^{*}}$ & 89.4 & $+1.88^{*}$ & 96.7 & $+0.50^{*}$ \\
yahoo-minilm         & 70.2 & $-0.04\phantom{^{*}}$ & 82.5 & $+1.82^{*}$ & 94.8 & $+0.29^{*}$ \\
\addlinespace
cqadupstack-lemur    & 4.0 & $-0.14\phantom{^{*}}$ & 20.0 & $+2.56^{*}$ & 67.3 & $+0.28\phantom{^{*}}$ \\
cqadupstack-muvera   & 56.9 & $-0.02\phantom{^{*}}$ & 75.8 & $+1.50^{*}$ & 92.4 & $+0.15\phantom{^{*}}$ \\
hotpotqa-harrier     & 61.8 & $+0.16\phantom{^{*}}$ & 78.6 & $+1.17^{*}$ & 93.2 & $+0.18\phantom{^{*}}$ \\
imagenet-align       & 30.1 & $-0.08\phantom{^{*}}$ & 53.6 & $+2.26^{*}$ & 84.5 & $+0.07\phantom{^{*}}$ \\
laion-clip           & 32.0 & $-0.07\phantom{^{*}}$ & 57.7 & $+1.31^{*}$ & 86.1 & $+0.20\phantom{^{*}}$ \\
yandex               & 29.6 & $0.00\phantom{^{*}}$ & 56.1 & $+0.38\phantom{^{*}}$ & 85.5 & $-0.07\phantom{^{*}}$ \\
\midrule
mean & 60.9 & $-0.02\phantom{^{*}}$ & 74.8 & $+1.58\phantom{^{*}}$ & 91.5 & $+0.25\phantom{^{*}}$ \\
\bottomrule
\end{tabular}
\end{table}

In practice each method is run at its own best $\lambda$. \zcref{tab:bestLambda} lets each choose $\lambda$ from the same grid, $\{0,0.1,0.5,1\}$, by cross-fitting over queries, and pools the three seeds.

At one bit the methods tie: the mean difference is $-0.02$ points, gain--shape is ahead on 6 of the 16 datasets, and the only significant difference is on glove ($-0.41$ points). At two bits gain--shape is better on every dataset, by $1.58$ points on average, from $+0.36$ on glove to $+2.56$ on cqadupstack-lemur, and significantly so on 14 of them; the two exceptions, glove and yandex, are also the two datasets that prefer the smallest gains (\zcref{sec:expWhichGain}). At four bits gain--shape is ahead by $0.25$ points on average, on 15 datasets, significantly on 8, with no significant loss. On the finer grid of seed $0$, $\{0,0.1,\dots,1\}$, the mean differences are $-0.13$, $+1.49$, and $+0.18$ points at one, two, and four bits, so the resolution of the grid does not change the comparison.

\subsection{Which gain}\label{sec:expWhichGain}

Because the code of gain--shape does not change with $\lambda$, comparing it across $\lambda$ compares gains alone, on the same code. We compare the three named gains of \zcref{sec:fixedCodeScale}: the unbiased gain ($\lambda=0$), the stored-norm gain, and the projection gain ($\lambda=1$), pooling the three seeds.

\begin{table}[t]
\centering
\caption{The unbiased gain beats the projection gain on every dataset at one and two bits, and the stored-norm gain on most; at one bit, a gain between the unbiased and the stored-norm gains beats the best named gain on five datasets. Gains on the cosine-optimal code, three rotation seeds pooled. Left and middle: recall@10 of the unbiased gain minus that of the projection gain and of the stored-norm gain. Right: gain--shape choosing $\lambda$ from all 21 values minus gain--shape choosing among the three named gains, both by 2-fold cross-fitting. Each entry: mean over the 16 datasets in percentage points, range over the datasets, and the number of datasets on which the difference is significantly positive / negative ($95\%$ bootstrap interval).}
\label{tab:namedGains}
\begin{tabular}{crcrcrc}
\toprule
& \multicolumn{2}{c}{unbiased $-$ projection} & \multicolumn{2}{c}{unbiased $-$ stored norm} & \multicolumn{2}{c}{family $-$ best named gain} \\
\cmidrule(lr){2-3}\cmidrule(lr){4-5}\cmidrule(lr){6-7}
$b$ & mean & range, $+/-$ & mean & range, $+/-$ & mean & range, $+/-$ \\
\midrule
1 & $+13.17$ & $[+2.90,+27.81]$, 16/0 & $+3.50$ & $[-1.62,+11.21]$, 13/2 & $+0.22$ & $[-0.04,+1.48]$, 5/0 \\
2 & $+3.36$  & $[+0.82,+7.23]$, 16/0  & $+0.82$ & $[-0.62,+2.45]$, 14/1  & $0.00$  & $[-0.08,+0.10]$, 0/0 \\
4 & $+0.15$  & $[0.00,+0.37]$, 12/0   & $+0.03$ & $[-0.06,+0.22]$, 1/0   & $0.00$  & $[-0.05,+0.06]$, 2/0 \\
\bottomrule
\end{tabular}
\end{table}

\begin{figure}[t]
\centering
\includegraphics[width=\textwidth]{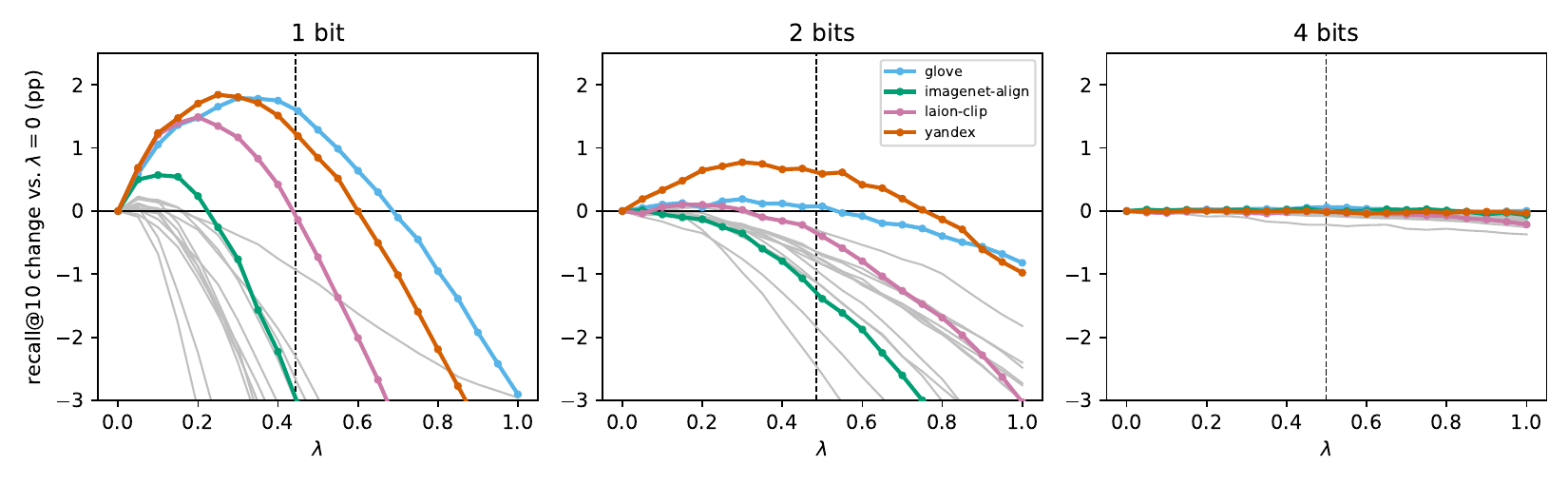}
\caption{The unbiased gain is not a universal win: at one bit, glove, yandex, laion-clip, and imagenet-align reach their best recall at a gain between the unbiased and the stored-norm gains, up to about $2$ points above the unbiased gain; at two bits mainly yandex does, and at four bits the choice of gain barely matters. Recall@10 of gain--shape at $\lambda$ minus its recall@10 at $\lambda=0$ (the unbiased gain, as in RaBitQ), in percentage points, averaged over three rotation seeds, $\lambda\in\{0,0.05,\dots,1\}$. Colored: glove, imagenet-align, laion-clip, and yandex; gray: the other 12 embedding datasets. Dashed line: the stored-norm gain, $\lambda=C/(1+C)$ with $C$ the mean cosine at that bit depth. The vertical axis is clipped at $-3$ points: towards the projection gain ($\lambda=1$), recall at one bit drops by $13$ points on average and by up to $28$.}
\label{fig:whichGain}
\end{figure}

\zcref{tab:namedGains} summarizes the comparisons, and \zcref{fig:whichGain} shows them per dataset, with the projection gain at $\lambda=1$ and the stored-norm gain at the dashed line. The unbiased gain beats the projection gain on every dataset at one and two bits, by $13.2$ and $3.4$ points on average, significantly everywhere; at four bits it is ahead by $0.15$ points, significantly on 12 datasets, with no significant loss. Against the stored-norm gain, the unbiased gain is ahead by $3.5$ points at one bit, significantly on 13 datasets, and by $0.8$ points at two bits, significantly on 14; at four bits the two tie ($+0.03$ points). The exceptions are the two $200$-dimensional datasets: glove prefers the stored-norm gain at one bit ($-1.6$ points for the unbiased gain), and yandex at one and two bits ($-1.2$ and $-0.6$ points).

The best gain of the whole family $\gamma_\lambda$ tells the same story (\zcref{fig:whichGain}). At one bit, 13 of the 16 datasets reach their best recall at $\lambda\le0.1$, that is, at a gain between $\gamma_{0.1}\approx1.19$ and the unbiased $1/\cos\theta\approx1.25$; laion-clip, yandex, and glove peak at $\lambda=0.2$, $0.25$, and $0.3$, closer to the stored-norm gain, which the family reaches at $\lambda\approx0.44$. At two bits glove and yandex again peak furthest from the unbiased end, at $\lambda=0.3$. This extends the observation of \citet{Tepper2026dr}, who compared the stored-norm and unbiased gains: across the whole family, the best gain depends on the dataset, and on these datasets it usually sits near the unbiased end.

Does the interior of the family matter, or does one of the three named gains always suffice? We let gain--shape choose its $\lambda$ from all 21 values of $\{0,0.05,\dots,1\}$, by cross-fitting, and compare it with gain--shape choosing, also by cross-fitting, among the three named gains alone. At one bit the full family is better by $0.22$ points on average and significantly better on five datasets: by $1.48$ points on laion-clip, $0.65$ on yandex, $0.61$ on imagenet-align, and $0.19$ and $0.14$ on imagenet-clip and landmark-nomic (\zcref{tab:namedGains}, right). On these datasets the best gain lies strictly between the named ones; yandex, for instance, peaks near $\lambda=0.25$, between the unbiased gain and the stored-norm gain ($\lambda\approx0.44$ at one bit), and far from the projection gain that minimizes the mean-squared reconstruction error. At two and four bits the named gains capture the best member of the family to within $0.1$ points on every dataset. Yandex and glove still peak between the two gains at two bits, at $\lambda=0.3$, but close enough to the stored-norm gain ($\lambda\approx0.48$ at two bits) that it recovers nearly all of the difference.

The unbiased gain at $\lambda=0$ is the choice of RaBitQ \citep{Gao2024rabitq} and of its extension to more bits \citep{Gao2025extrabitq}, whose cosine-optimal code it shares; \zcref{fig:whichGain} therefore measures each gain against their quantizer. Tuning the gain improves on it at one bit by $0.40$ points on average and significantly on six datasets, by up to $1.9$ points on yandex, $1.7$ on glove, and $1.5$ on laion-clip; at two and four bits the two are within $0.1$ points on average. The comparison with OSQ goes the other way. At one bit, OSQ at its best $\lambda$ beats the fixed unbiased gain significantly on four datasets, by up to $1.7$ points on glove, because it can move its gain. At two bits, the fixed unbiased gain beats OSQ at its best $\lambda$ by $1.55$ points, significantly on 14 datasets, because OSQ's code degrades.

\subsection{Why the best gain depends on the dataset}\label{sec:datasetDependence}

The mechanism is the same on every dataset. At a given bit depth the cosine between a vector and its code is a constant of the rotation and the grid (\zcref{sec:expGainCode}), so $\gamma_\lambda(\cos\theta)$ is the same function of $\lambda$ everywhere, and the code cost of OSQ appears on every dataset at two bits (\zcref{sec:expMatched}). What varies is how much a given gain is worth. At one bit, moving from the projection gain to $\gamma_{0.1}$ raises recall@10 by $3$ points on cqadupstack-lemur and by $27$ points on inaturalist-resnet; at two bits, by $0.9$ points on glove and $7.3$ on inaturalist-resnet. Most datasets prefer gains near the unbiased end of the family, while glove and yandex prefer gains closer to the stored norm (\zcref{sec:expWhichGain}). The trade-off of OSQ shifts with them: at two bits its best $\lambda$ ranges from $0$ to $0.8$ across datasets (\zcref{sec:expGainCode}).

The score-error law of \citet{Tepper2026dr} explains why the value of a gain depends on the data. For a candidate stored with gain $\gamma$, the component of the centered query $\mat R(\vect q-\vect\mu)$ along the candidate contributes a bias proportional to $1-\gamma\cos\theta$, which a larger gain removes (it vanishes at the unbiased gain $\gamma=1/\cos\theta$). The orthogonal component contributes zero-mean noise whose variance grows as $\gamma^2\sin^2\theta$, which a larger gain amplifies. Lowering $\lambda$ therefore trades bias for variance, and which side wins depends on how much of each query lies along, versus orthogonal to, the candidates near its top-$k$ boundary: a property of the embedding geometry, not of the quantizer. The centered query also changes with the candidate's cluster, so candidates from different clusters near the boundary see bias and noise of different sizes, through $\norm{\vect q-\vect\mu}{2}$. This applies to OSQ and gain--shape alike. Predicting the best gain per dataset, for instance by evaluating the recall estimator of \citet{Tepper2026dr} at the gains $\gamma_\lambda$, is left to future work.

One dataset-dependent effect is specific to OSQ. At two bits, its recall drops when $\lambda$ goes from $0.1$ to $0$ on several datasets, by up to $1.5$ points on yandex and cqadupstack-lemur, while gain--shape changes by less than $0.4$ points on the same datasets. At $\lambda=0$ only the component of the error parallel to the vector is penalized; OSQ's interval keeps widening (its mean gain grows from $1.03$ at $\lambda=0.1$ to $1.05$ at $\lambda=0$) and its code keeps degrading (\zcref{tab:codeShape}).

\section{Conclusion}\label{sec:conclusion}

Gain--shape quantizers store a code for the direction of a vector and a gain for its magnitude, and the gain is usually fixed by an argument about the reconstruction: the projection gain minimizes the mean-squared reconstruction error, the stored norm preserves the length, and the unbiased gain removes the bias of inner-product estimates. We have shown that all three belong to one family, $\gamma_\lambda(\cos\theta)$, the scale that minimizes the anisotropic loss of ScaNN and OSQ for a fixed code, and that the cosine-optimal code is the optimal code for every member of the family (\zcref{prop:decoupled,cor:lambdaZero}), with the tie at $\lambda=0$ broken by the orthogonal error. The code can therefore be computed once and the gain chosen afterwards, at no cost to the code.

The family also accounts for OSQ. OSQ minimizes the same loss, but a single interval sets both its rounding thresholds and its scale, so a change of $\lambda$ moves OSQ's code as well as its gain. At one bit this costs almost nothing: the threshold stays close to zero, and OSQ is, up to that threshold, a member of the family for every $\lambda$; at $\lambda=1$ its optimum over symmetric intervals is the cosine-optimal quantizer. Below $\lambda=1$ at two bits, OSQ pays for a better gain with a worse code. On 16 VIBE embedding datasets, fixing the code and tuning the gain matches OSQ at one bit, is ahead of it at two bits on every dataset by $1.6$ points of recall@10 on average, and stays slightly ahead at four bits ($0.25$ points, roughly on par), where the cosine between a vector and its code is close to $1$ and every member of the family is close to the stored norm.

The best gain depends on the data. Most of the embedding datasets prefer gains near the unbiased gain, the choice of RaBitQ, but at one bit several prefer a gain between the unbiased and the stored-norm gains, which beats RaBitQ's gain by up to $1.9$ points and every gain from the literature by up to $1.5$ points; the two attention datasets prefer smaller gains still. Because the code does not depend on $\lambda$, choosing the gain per dataset is cheap: the code stays the same, and only the gain stored with each vector is recomputed, from its cosine and norm.

Several directions remain open. The best gain is currently chosen by tuning; predicting it from the data, for instance with the recall estimator of \citet{Tepper2026dr} or from a small sample of queries, would remove that step. The gain could also be chosen per cluster or per vector instead of per dataset, again without re-encoding. Our evaluation keeps queries at full precision; how the choice of gain interacts with query quantization, as used by Lucene and RaBitQ, is untested. Finally, the family is derived for symmetric uniform grids. Extending it to asymmetric intervals, to non-uniform codebooks such as those of TurboQuant \citep{Zandieh2026turboquant}, and to product quantization, where ScaNN \citep{Guo2020scann} uses the same anisotropic loss to learn its codebooks, would show whether separating the code from the gain helps beyond scalar quantization.

\bibliographystyle{plainnat}
\bibliography{refs}

@inproceedings{Vargaftik2021drive,
  title     = {{DRIVE}: One-bit Distributed Mean Estimation},
  author    = {Vargaftik, Shay and Ben-Basat, Ran and Portnoy, Amit and Mendelson, Gal and Ben-Itzhak, Yaniv and Mitzenmacher, Michael},
  booktitle = {Advances in Neural Information Processing Systems (NeurIPS)},
  year      = {2021}
}

@article{Jegou2011pq,
  title   = {Product Quantization for Nearest Neighbor Search},
  author  = {J{\'e}gou, Herv{\'e} and Douze, Matthijs and Schmid, Cordelia},
  journal = {IEEE Transactions on Pattern Analysis and Machine Intelligence},
  volume  = {33},
  number  = {1},
  pages   = {117--128},
  year    = {2011}
}

@article{Gao2024rabitq,
  title   = {{RaBitQ}: Quantizing High-Dimensional Vectors with a Theoretical Error Bound for Approximate Nearest Neighbor Search},
  author  = {Gao, Jianyang and Long, Cheng},
  journal = {Proceedings of the ACM on Management of Data (SIGMOD)},
  volume  = {2},
  number  = {3},
  year    = {2024}
}

@inproceedings{Tepper2026ash,
  title     = {{ASH}: Asymmetric Scalar Hashing With Learned Dimensionality Reduction for High-Fidelity Vector Quantization},
  author    = {Tepper, Mariano and Willke, Theodore},
  booktitle = {Proceedings of the 35th ACM International Conference on Information and Knowledge Management (CIKM '26)},
  pages     = {4625--4636},
  year      = {2026},
  doi       = {10.1145/3799682.3841072},
  note      = {arXiv:2606.07870}
}

@misc{Tepper2026dr,
  title  = {Configuring Project-then-Quantize Embedding Compression: An Exact Distortion-Rate Law and Recall Prediction},
  author = {Tepper, Mariano and Teofili, Tommaso and Veasey, Thomas},
  year   = {2026},
  note   = {To appear}
}

@article{Max1960quant,
  title   = {Quantizing for Minimum Distortion},
  author  = {Max, Joel},
  journal = {IRE Transactions on Information Theory},
  volume  = {6},
  number  = {1},
  pages   = {7--12},
  year    = {1960}
}

@article{Sabin1984product,
  title   = {Product Code Vector Quantizers for Waveform and Voice Coding},
  author  = {Sabin, Michael J. and Gray, Robert M.},
  journal = {IEEE Transactions on Acoustics, Speech, and Signal Processing},
  volume  = {32},
  number  = {3},
  pages   = {474--488},
  year    = {1984}
}

@book{Gersho1992vq,
  title     = {Vector Quantization and Signal Compression},
  author    = {Gersho, Allen and Gray, Robert M.},
  publisher = {Kluwer Academic Publishers},
  year      = {1992}
}

@article{Gao2025extrabitq,
  title   = {Practical and Asymptotically Optimal Quantization of High-Dimensional Vectors in {Euclidean} Space for Approximate Nearest Neighbor Search},
  author  = {Gao, Jianyang and Gou, Yutong and Xu, Yuexuan and Yang, Yongyi and Long, Cheng and Wong, Raymond Chi-Wing},
  journal = {Proceedings of the ACM on Management of Data (SIGMOD)},
  volume  = {3},
  number  = {3},
  pages   = {202:1--202:26},
  year    = {2025},
  doi     = {10.1145/3725413}
}

@misc{Jaasaari2025vibe,
  title         = {{VIBE}: Vector Index Benchmark for Embeddings},
  author        = {J{\"a}{\"a}saari, Elias and Hyv{\"o}nen, Ville and Ceccarello, Matteo and Roos, Teemu and Aum{\"u}ller, Martin},
  year          = {2025},
  eprint        = {2505.17810},
  archivePrefix = {arXiv},
  primaryClass  = {cs.LG}
}

@inproceedings{Guo2020scann,
  title     = {Accelerating Large-Scale Inference with Anisotropic Vector Quantization},
  author    = {Guo, Ruiqi and Sun, Philip and Lindgren, Erik and Geng, Quan and Simcha, David and Chern, Felix and Kumar, Sanjiv},
  booktitle = {Proceedings of the 37th International Conference on Machine Learning (ICML)},
  series    = {Proceedings of Machine Learning Research},
  volume    = {119},
  pages     = {3887--3896},
  year      = {2020}
}

@article{Hamkins2002spherical,
  title   = {Gaussian Source Coding with Spherical Codes},
  author  = {Hamkins, Jon and Zeger, Kenneth},
  journal = {IEEE Transactions on Information Theory},
  volume  = {48},
  number  = {11},
  pages   = {2980--2989},
  year    = {2002},
  doi     = {10.1109/TIT.2002.804056}
}

@inproceedings{Vargaftik2022eden,
  title     = {{EDEN}: Communication-Efficient and Robust Distributed Mean Estimation for Federated Learning},
  author    = {Vargaftik, Shay and Ben Basat, Ran and Portnoy, Amit and Mendelson, Gal and Ben-Itzhak, Yaniv and Mitzenmacher, Michael},
  booktitle = {Proceedings of the 39th International Conference on Machine Learning (ICML)},
  series    = {Proceedings of Machine Learning Research},
  volume    = {162},
  pages     = {21984--22014},
  year      = {2022}
}

@article{Aguerrebere2023lvq,
  title   = {Similarity Search in the Blink of an Eye with Compressed Indices},
  author  = {Aguerrebere, Cecilia and Bhati, Ishwar Singh and Hildebrand, Mark and Tepper, Mariano and Willke, Theodore},
  journal = {Proceedings of the VLDB Endowment},
  volume  = {16},
  number  = {11},
  pages   = {3433--3446},
  year    = {2023},
  doi     = {10.14778/3611479.3611537}
}

@inproceedings{Indyk1998lsh,
  title     = {Approximate Nearest Neighbors: Towards Removing the Curse of Dimensionality},
  author    = {Indyk, Piotr and Motwani, Rajeev},
  booktitle = {Proceedings of the 30th Annual ACM Symposium on Theory of Computing (STOC)},
  pages     = {604--613},
  year      = {1998},
  doi       = {10.1145/276698.276876}
}

@inproceedings{Charikar2002simhash,
  title     = {Similarity Estimation Techniques from Rounding Algorithms},
  author    = {Charikar, Moses S.},
  booktitle = {Proceedings of the 34th Annual ACM Symposium on Theory of Computing (STOC)},
  pages     = {380--388},
  year      = {2002},
  doi       = {10.1145/509907.509965}
}

@inproceedings{Weiss2008spectral,
  title     = {Spectral Hashing},
  author    = {Weiss, Yair and Torralba, Antonio and Fergus, Rob},
  booktitle = {Advances in Neural Information Processing Systems 21 (NIPS)},
  pages     = {1753--1760},
  year      = {2008}
}

@article{Gong2013itq,
  title   = {Iterative Quantization: A Procrustean Approach to Learning Binary Codes for Large-Scale Image Retrieval},
  author  = {Gong, Yunchao and Lazebnik, Svetlana and Gordo, Albert and Perronnin, Florent},
  journal = {IEEE Transactions on Pattern Analysis and Machine Intelligence},
  volume  = {35},
  number  = {12},
  pages   = {2916--2929},
  year    = {2013},
  doi     = {10.1109/TPAMI.2012.193}
}

@inproceedings{Ge2013opq,
  title     = {Optimized Product Quantization for Approximate Nearest Neighbor Search},
  author    = {Ge, Tiezheng and He, Kaiming and Ke, Qifa and Sun, Jian},
  booktitle = {Proceedings of the IEEE Conference on Computer Vision and Pattern Recognition (CVPR)},
  pages     = {2946--2953},
  year      = {2013},
  doi       = {10.1109/CVPR.2013.379}
}

@inproceedings{Rastegari2016xnor,
  title     = {{XNOR-Net}: {ImageNet} Classification Using Binary Convolutional Neural Networks},
  author    = {Rastegari, Mohammad and Ordonez, Vicente and Redmon, Joseph and Farhadi, Ali},
  booktitle = {Computer Vision -- ECCV 2016},
  series    = {Lecture Notes in Computer Science},
  volume    = {9908},
  pages     = {525--542},
  year      = {2016},
  doi       = {10.1007/978-3-319-46493-0_32}
}

@inproceedings{Zandieh2026turboquant,
  title     = {{TurboQuant}: Online Vector Quantization with Near-optimal Distortion Rate},
  author    = {Zandieh, Amir and Daliri, Majid and Hadian, Majid and Mirrokni, Vahab},
  booktitle = {International Conference on Learning Representations (ICLR)},
  year      = {2026},
  note      = {arXiv:2504.19874}
}

@misc{Veasey2024osq,
  title        = {Understanding Optimized Scalar Quantization},
  author       = {Veasey, Thomas},
  howpublished = {Elasticsearch Labs blog, \url{https://www.elastic.co/search-labs/blog/scalar-quantization-optimization}},
  month        = dec,
  year         = {2024}
}

@misc{Veasey2024sq,
  title        = {Scalar Quantization Optimized for Vector Databases},
  author       = {Veasey, Thomas and Trent, Benjamin},
  howpublished = {Elasticsearch Labs blog, \url{https://www.elastic.co/search-labs/blog/vector-db-optimized-scalar-quantization}},
  month        = apr,
  year         = {2024}
}

@article{Tepper2024leanvec,
  title   = {{LeanVec}: Searching vectors faster by making them fit},
  author  = {Tepper, Mariano and Bhati, Ishwar Singh and Aguerrebere, Cecilia and Hildebrand, Mark and Willke, Theodore L.},
  journal = {Transactions on Machine Learning Research},
  volume  = {2024},
  year    = {2024},
  url     = {https://openreview.net/forum?id=arPz4zMSam}
}

\appendix

\section{Attention embeddings}\label{app:attention}

VIBE includes two approximate-attention datasets, llama-128-ip and yi-128-ip \citep{Jaasaari2025vibe}. Each is extracted from one attention head of a long-context language model (Llama-3-8B-Instruct-262k and Yi-6B-200K) run on a book-length prompt: the corpus holds the key vectors and the queries are query vectors of the same head, $d=128$, compared by inner product. Keys and queries come from separate learned projections, so the queries are far out of distribution, and the task is approximate attention rather than search over embeddings. We therefore keep them out of the main results, which concern vector search over embeddings, and report them here, with the same protocol as \zcref{sec:experiments} ($257$ and $188$ thousand keys, $507$ and $433$ clusters). Numbers pool the three seeds.

\begin{table}[t]
\centering
\caption{On the two attention datasets, unlike the embedding datasets, OSQ is ahead of gain--shape at every bit depth, and smaller gains are preferred: the unbiased gain loses to the stored norm at one and two bits. The attention datasets, three rotation seeds pooled. OSQ: recall@10 (\%) at OSQ's best $\lambda\in\{0,0.1,0.5,1\}$, chosen by 2-fold cross-fitting; best $\lambda$: the value with the highest mean recall. $\Delta$: gain--shape minus OSQ, each at its own cross-fitted best $\lambda$. Unbiased gain minus stored-norm gain and minus projection gain, on the cosine-optimal code. All differences in percentage points; $^{*}$: the $95\%$ bootstrap interval excludes zero. Last two columns: mean $\cos\theta$ of the cosine-optimal code and of OSQ at $\lambda=1$ (seed $0$).}
\label{tab:attention}
\begin{tabular}{lcrcrrrrr}
\toprule
& & & OSQ & & \multicolumn{2}{c}{unbiased minus} & \multicolumn{2}{c}{$\cos\theta$} \\
\cmidrule(lr){6-7}\cmidrule(lr){8-9}
dataset & $b$ & OSQ & best $\lambda$ & $\Delta$ & stored norm & projection & cosine-opt. & OSQ \\
\midrule
llama & 1 &  1.8 & 0.5 & $-0.18^{*}$ & $-0.34^{*}$ & $-0.22^{*}$ & 0.7995 & 0.8038 \\
llama & 2 &  8.4 & 0.5 & $-0.62^{*}$ & $-1.05^{*}$ & $-1.08^{*}$ & 0.9403 & 0.9424 \\
llama & 4 & 52.4 & 1   & $-3.97^{*}$ & $-0.15^{*}$ & $-0.29^{*}$ & 0.9951 & 0.9953 \\
\addlinespace
yi    & 1 &  7.2 & 0.5 & $-0.18\phantom{^{*}}$ & $-0.55^{*}$ & $+1.12^{*}$ & 0.7997 & 0.8042 \\
yi    & 2 & 25.9 & 0.5 & $-0.71^{*}$ & $-0.57^{*}$ & $+0.66^{*}$ & 0.9404 & 0.9426 \\
yi    & 4 & 71.1 & 0.5 & $-0.35\phantom{^{*}}$ & $-0.09\phantom{^{*}}$ & $-0.05\phantom{^{*}}$ & 0.9951 & 0.9953 \\
\bottomrule
\end{tabular}
\end{table}

Recall is low for both methods (\zcref{tab:attention}). At its best $\lambda$, OSQ reaches a recall@10 of $1.8\%$, $8.4\%$, and $52.4\%$ on llama at one, two, and four bits, and $7.2\%$, $25.9\%$, and $71.1\%$ on yi. Unlike on the embedding datasets, OSQ at its best $\lambda$ is ahead of gain--shape at every bit depth: by $0.18$, $0.62$, and $3.97$ points on llama, all significant, and by $0.18$, $0.71$, and $0.35$ points on yi, significant at two bits only. The gains preferred are also different: on the cosine-optimal code, the unbiased gain loses to the stored-norm gain on both datasets at one and two bits (by $0.3$ to $1.1$ points), and on llama also to the projection gain. On the grid $\{0,0.1,0.5,1\}$, OSQ's own best $\lambda$ is $0.5$ on both datasets at one and two bits; at one bit, every embedding dataset prefers $\lambda\le0.4$.

The shape of the code behaves as on the embedding datasets: the cosine-optimal code reaches a mean cosine of $0.800$, $0.940$, and $0.995$, and OSQ's cosine falls as $\lambda$ decreases at two bits. Two differences remain. OSQ's cosine at $\lambda=1$ is higher than that of the cosine-optimal code by $0.004$ at one bit and $0.002$ at two bits, about three times the margin on the embedding datasets, which suggests that OSQ's asymmetric interval is worth more here. And at four bits OSQ is ahead of gain--shape on llama by $2.5$ to $3.5$ points at every $\lambda$, even though the two codes reach the same cosine; we do not have an explanation for this gap. Recall may also be the wrong measure for these workloads, since approximate attention cares about the error in the attention output rather than the exact top-$k$ keys \citep{Jaasaari2025vibe}.

\section{Per-dataset results}\label{app:perDataset}

\zcref[range]{fig:perDatasetB1,fig:perDatasetB4} show recall@10 against $\lambda$ for OSQ and gain--shape on each of the 16 embedding datasets, at seed $0$.

\begin{figure}[p]
\centering
\includegraphics[width=\textwidth]{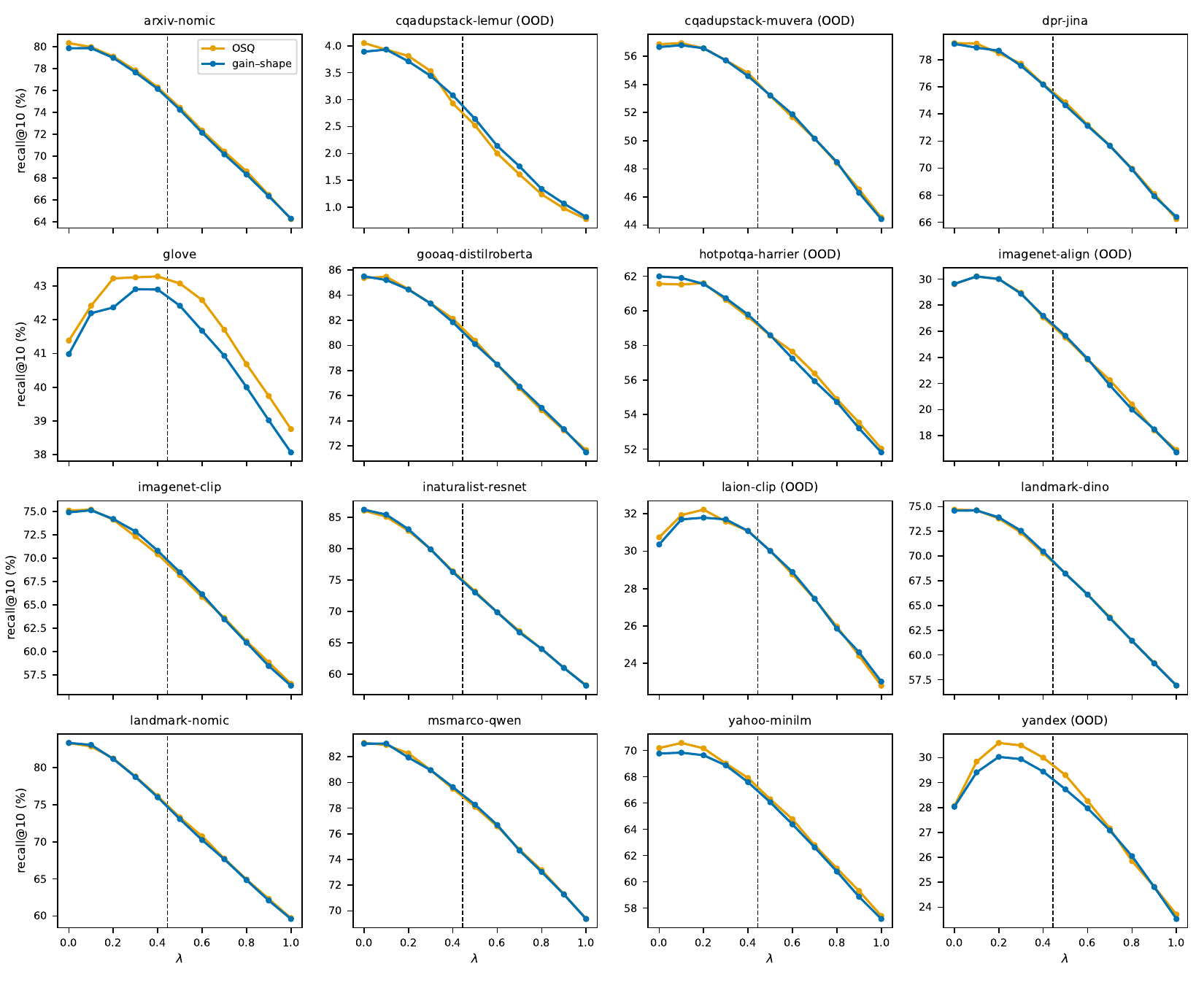}
\caption{At one bit, OSQ and gain--shape are within $0.9$ points of each other at every $\lambda$ on every dataset, while $\lambda$ itself moves recall by $3$ to $28$ points. Recall@10 against $\lambda$ at one bit, OSQ and gain--shape (cosine-optimal code, gain $\gamma_\lambda$), on each embedding dataset (rotation seed $0$). OOD: out-of-distribution queries. Dashed line: the stored-norm gain of gain--shape for that dataset, $\lambda=C/(1+C)$ with $C$ its mean cosine ($\lambda=0$ is the unbiased gain and $\lambda=1$ the projection gain).}
\label{fig:perDatasetB1}
\end{figure}

\begin{figure}[p]
\centering
\includegraphics[width=\textwidth]{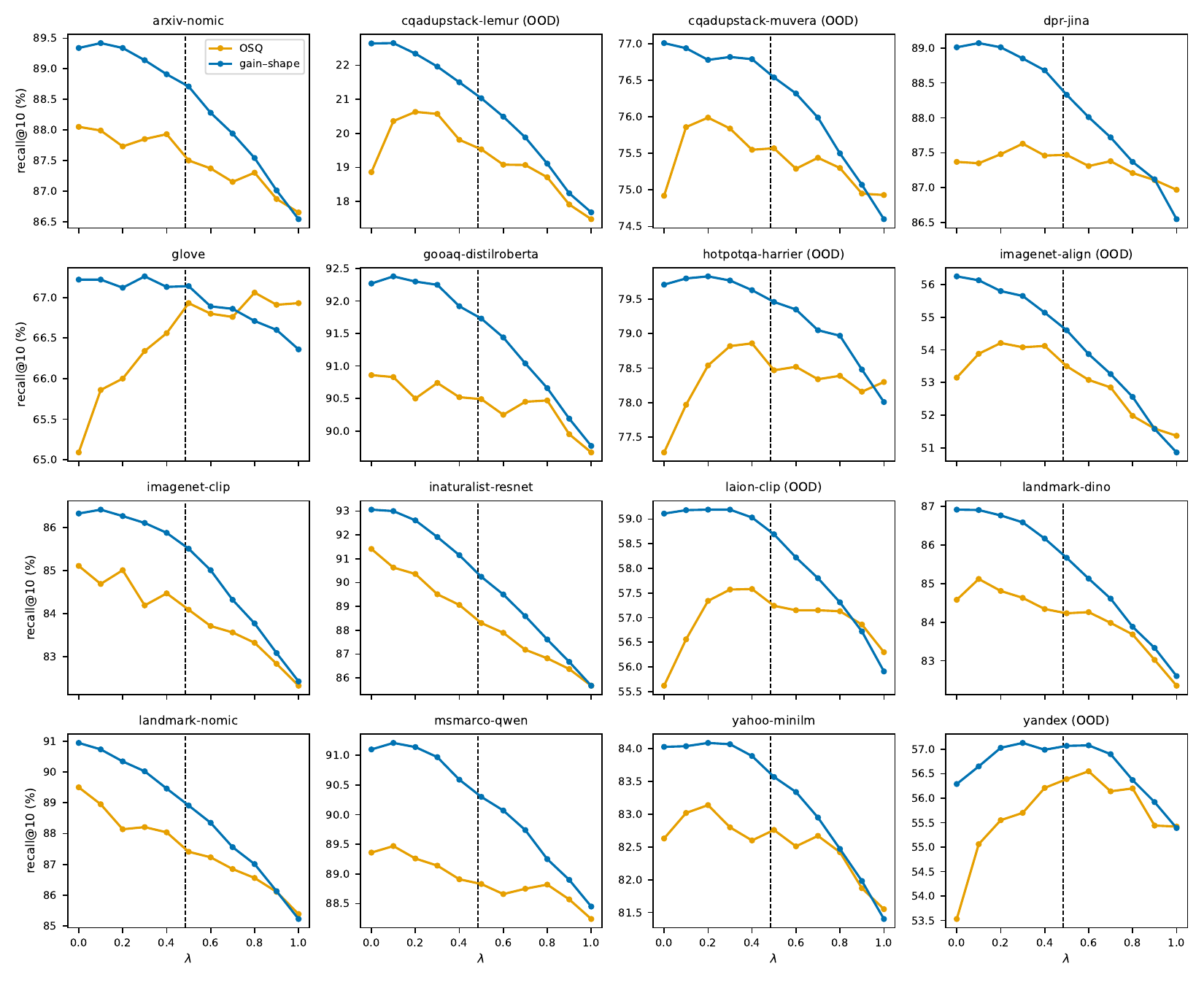}
\caption{At two bits, gain--shape is above OSQ on every dataset for $\lambda\le0.7$, by up to $3.8$ points; OSQ catches up only near $\lambda=1$. As \zcref{fig:perDatasetB1}, at two bits.}
\label{fig:perDatasetB2}
\end{figure}

\begin{figure}[p]
\centering
\includegraphics[width=\textwidth]{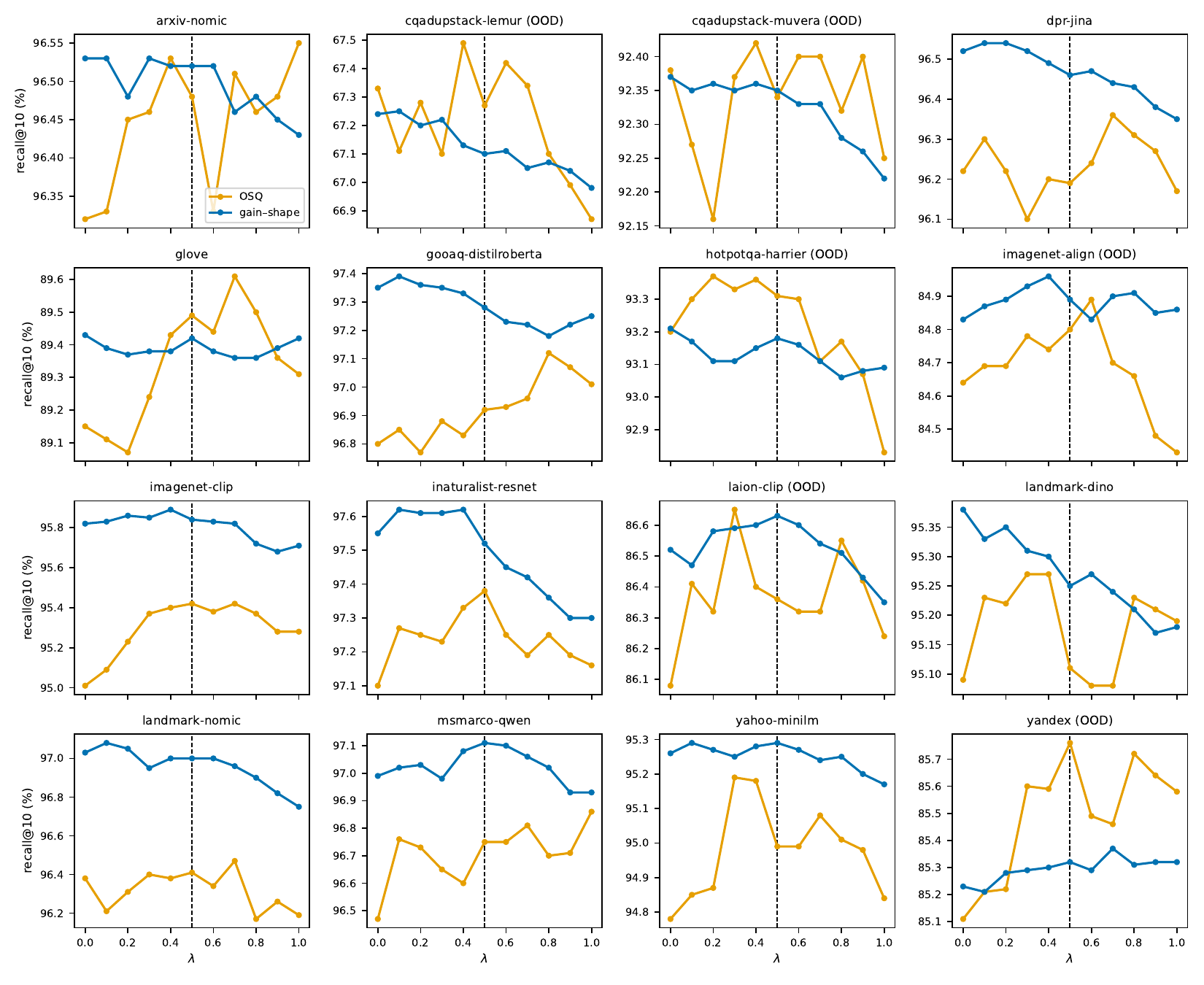}
\caption{At four bits, both methods are nearly flat in $\lambda$ (gain--shape moves by at most $0.33$ points), and they are within $0.9$ points of each other. As \zcref{fig:perDatasetB1}, at four bits.}
\label{fig:perDatasetB4}
\end{figure}

\end{document}